\documentclass[aps,prb,twocolumn,floatfix, superscriptaddress]{revtex4-2}
\usepackage{times}
\usepackage{epsfig}
\usepackage{amsmath}
\usepackage{amssymb}
\usepackage{graphicx}
\usepackage{bbold}
\usepackage{hyperref}
\usepackage[switch]{lineno}
\usepackage{pifont}
\usepackage{bbding}
\hypersetup{colorlinks=true,citecolor=red,linkcolor=blue}

\begin{document}
\title{Frequency as a Selective Switch: Distinct Pathways to Metallization and Localization in a Half-Filled Photo-Driven Peierls-Hubbard Model}
\author{Ying Li}
\affiliation{College of Physics and Technology, Guangxi Normal University, Guilin, 541004, China}
\author{Zhenyu Cheng}
\email{Contact author: zhenyucheng@stu.gxnu.edu.cn}
\affiliation{College of Physics and Technology, Guangxi Normal University, Guilin, 541004, China}
\author{Hao Yue}
\affiliation{College of Physics and Technology, Guangxi Normal University, Guilin, 541004, China}
\author{Xiang Hu}
\affiliation{College of Physics and Technology, Guangxi Normal University, Guilin, 541004, China}
\author{Hantao Lu}
\affiliation{Lanzhou Center for Theoretical Physics, Key Laboratory of Theoretical Physics of Gansu Province, and Key Laboratory of Quantum Theory and Applications of MoE, Lanzhou University, Lanzhou, Gansu 730000, China}
\author{Zhongbing Huang}
\affiliation{School of Physics, Hubei University, Wuhan 430062, China}
\author{Liang Du}
\email{Contact author: liangdu@gxnu.edu.cn}
\affiliation{College of Physics and Technology, Guangxi Normal University, Guilin, 541004, China}

\begin{abstract}
We study the non-equilibrium dynamics of the half-filled one-dimensional Peierls-Hubbard model using time-dependent exact diagonalization. By pumping two representative characteristic frequencies of the equilibrium linear absorption spectrum, we reveal a frequency-selective switching between coherent metallization and localized insulating dynamics. 
The low-frequency excitation $\Omega=8.3$, which primarily probes the Mott gap and the inter-dimer charge-transfer channel, produces doublon-holon pairs with appreciable inter-dimer mobility, as evidenced by the enhancement of the inter-dimer kinetic energy, the growth of long-range doublon-holon correlations, and the transfer of spectral weight toward low energies in the non-equilibrium optical conductivity. 
In contrast, the high-frequency excitation $\Omega=11.0$, dominated by intra-dimer charge transfer, generates localized intra-dimer excitons (doublon-holon pairs within a dimer) without activating a coherent inter-dimer conducting channel.
After the pulse, these excitons are converted into inert
intra-dimer doublon-doublon ($dd$) configurations, and the system
remains an insulator. 
An eigenstate-resolved analysis on a smaller, fully diagonalizable
cluster attributes this conversion to quantum interference between two
near-degenerate two-photon excited states carrying predominantly
excitonic and $dd$ character, respectively. Our results demonstrate that doublon production alone is not
sufficient for photoinduced metallization: coherent inter-dimer
charge motion is the essential ingredient. More generally, the pump frequency acts as a selective switch that maps distinct equilibrium absorption resonances onto qualitatively different non-equilibrium pathways.
\end{abstract}
\date{\today}
\maketitle

\section{INTRODUCTION}
\label{sec:intro}
Ultrafast optical excitation provides a powerful means of driving correlated electron systems far from thermal equilibrium, where the interplay between charge, spin, and lattice degrees of freedom can give rise to transient states with properties that have no direct equilibrium counterpart \cite{aoki:rmp2014,delatorre:rmp2021,husq:cpl2023,murakami:rmp2025}. 
In particular, photoinduced changes in correlated insulators offer an opportunity to control electronic transport on ultrafast time scales and to clarify how collective electronic states emerge from microscopic excitations \cite{mentink:nc2015,kaneko:prl2019,murakami:prl2023}. 
Among these systems, one-dimensional correlated chains provide a particularly useful setting: their microscopic degrees of freedom can be followed in real time with numerically controlled accuracy, while retaining the essential competition between interaction, hopping, and lattice effects \cite{rincon:prb2021,murakami:prl2023,cheng:prl2025,nakamoto:prb2026}.

A paradigmatic example is the one dimensional half-filled Peierls-Hubbard (dimerized Hubbard) chain~\cite{maeshima:prb2006,maeshima:jpsj2007}, in which a strong on-site Coulomb repulsion $U$ competes with an alternating hopping amplitude
$t_{\mathrm{h}}(1\pm\delta)$ between neighboring sites.
This dimerization partitions electronic motion into strong intra-dimer
and weak inter-dimer processes and is known to open a charge
gap. At half filling, a Peierls gap is already present
in the noninteracting limit, yielding a band insulator, while the
on-site Coulomb repulsion further favors Mott
localization~\cite{xur:prb2025}. 
The ground-state
phase structure of this model has been characterized through its
entanglement spectrum, where the dimerized phase and the
interaction-driven topological sectors are identified by the
degeneracy pattern of the dominant entanglement
eigenvalues~\cite{yebt:prb2016}.
Despite its minimal form, the model is the standard description of
quasi-one-dimensional dimerized Mott insulators such as the organic
spin-Peierls compounds TTTA~\cite{fujita:sci1999} and
K-TCNQ~\cite{lepine:prb1978}, whose photoinduced dimerization dynamics has
been demonstrated experimentally~\cite{koshihara:prb1991,matsuzaki:prl2003,okamoto:prl2006}. In equilibrium, this competition between the two
energy scales is directly reflected in the density of states and in the linear
optical absorption spectrum, where distinct resonances can be assigned to
intra-dimer and inter-dimer charge-transfer processes~\cite{maeshima:prb2006,maeshima:jpsj2007}.

Building on this equilibrium understanding, previous studies have established
that resonant photoexcitation of dimerized Mott insulators generates
doublon--holon excitations with distinct spatial characters, which can be
traced to intra-dimer and inter-dimer charge-transfer (CT) processes with
different dynamical properties~\cite{maeshima:prb2006,maeshima:jpsj2007}.
Early real-time studies of holon-doublon pairs in one-dimensional Hubbard insulators further established that the pair is long-lived and that its decay to the underlying spin background is strongly suppressed \cite{Al-Hassanieh:prl2008}.
Studies of high-harmonic generation have further shown that nonlinear
optical responses are sensitive to doublon-holon recombination, pair
dispersion, and intraband carrier motion, providing complementary
insight into the many-body dynamics of photoexcited Mott insulators \cite{murakami:prb2021}.
A key lesson
from these studies is that the transport response of a photoexcited state is
governed not by the total doublon population, but by the ability of the
photogenerated carriers to move and separate coherently across
dimers~\cite{maeshima:prb2006}. 
This view is further supported by studies showing that photoinduced
Drude weights in one-dimensional Mott insulators depend critically on
charge fluctuations associated with doublon--holon creation and
recombination \cite{yamaguchi:prb2022}.
More recently, time-dependent exact-diagonalization
studies at quarter filling have demonstrated photoinduced switching from a
Mott insulator to a metallic state, in which photogenerated doublons act as
mobile carriers and enhance the Drude response~\cite{shaocan:prb2024,shaocan:cpb2026}. 
These
findings naturally raise a question: if different optical resonances involve
different microscopic charge-transfer processes, can the excitation frequency
itself control whether a photoexcited doublon--holon pair develops into a
mobile carrier or remains predominantly localized? And how is this distinction
encoded in the microscopic dynamics that connect the initial optical
excitation to the eventual transport response? Answering these questions
requires following the real-time evolution of the photoexcited many-body
state, rather than characterizing the excitation solely by the total doublon
population~\cite{murakami:prl2023}.

In this work, we address these questions by investigating the half-filled
Peierls-Hubbard chain -- in contrast to the quarter-filled systems studied
previously -- using time-dependent exact diagonalization based on the Lanczos
algorithm. We first identify the two dominant resonances of the equilibrium
linear absorption spectrum and then follow, in real time, the evolution of the
photoexcited state under resonant pumping at these frequencies, $\Omega=8.3$
and $11.0$. By decomposing the current operator into inter-dimer and
intra-dimer contributions, and by tracking the energy redistribution,
doublon--holon correlations, local dimer configurations, and the
time-dependent optical conductivity, we establish a direct link between the
microscopic character of the initial excitation and the ensuing charge
dynamics. The two resonances lead to qualitatively different pathways. The
low-frequency excitation ($\Omega=8.3$), which probes the Mott gap through the
inter-dimer charge-transfer channel, generates doublon--holon pairs that
acquire substantial inter-dimer mobility, producing a pronounced low-energy
optical response---the hallmark of a photoinduced metallic state. The
high-frequency excitation ($\Omega=11.0$), dominated by intra-dimer charge
transfer, instead creates localized excitons that fail to establish coherent
inter-dimer transport.
After the pulse, these excitons are converted into inert doubly
occupied dimer ($dd$) configurations and the system remains
insulating, an eigenstate-resolved analysis on a smaller, fully
diagonalizable cluster attributes this conversion to quantum
interference between two near-degenerate two-photon excited states.

Two conclusions follow. First, doublon production alone is not sufficient for photoinduced
metallization: what matters is whether the excitation can be converted
into coherent inter-dimer motion. Indeed, the high-frequency channel,
despite generating a comparable doublon population, leaves the system
insulating -- a direct demonstration that doublon production and
photoinduced metallization are distinct effects.
Second, the laser frequency acts as a selective switch that
routes photoexcited charges into qualitatively different pathways: mapping
each resonance of the equilibrium absorption spectrum onto its
non-equilibrium fate links the Mott-gap (inter-dimer) excitation to
metallization and the intra-dimer excitation to thermalization within the
insulating manifold. These findings provide a refined blueprint for optically
controlling correlated insulators and highlight the conditional role of
lattice dimerization, which is negligible in equilibrium and under weak
driving but becomes decisive in the strong-field nonlinear regime.

The remainder of this paper is organized as follows. In Sec.~\ref{sec:model}, we introduce the Peierls-Hubbard model and detail the time-dependent exact diagonalization method. Section~\ref{sec:equilibrium} presents the equilibrium density of states and linear absorption spectrum, identifying the two
pump frequencies used in the non-equilibrium study. In Sec.~\ref{sec:non_equilibrium}, we present our main results on the
frequency-selective dynamics, including the kinetic-energy decomposition, the
time-dependent optical conductivity, the local dimer configurations, and the
doublon--holon correlations. A summary and discussion are given in Sec.~\ref{sec:concl}.

\section{Model and Method}
\label{sec:model}

We consider the one-dimensional Peierls-Hubbard model described by the Hamiltonian,
\begin{align}
H = & -t_{\mathrm{h}}\sum_{i,\sigma}\left(1 + \delta (-1)^{i}\right)\left(c_{i\sigma}^{\dagger}c_{i+1,\sigma} + \mathrm{H.c.}\right) \nonumber \\
    & + U \sum_{i} n_{i\uparrow}n_{i\downarrow} - \mu \sum_{i,\sigma} n_{i\sigma},
\label{eq:eqH}
\end{align}
where $c_{i\sigma}^{\dagger}$ ($c_{i\sigma}$) creates (annihilates) a
fermion at site $i$ with spin $\sigma=\uparrow,\downarrow$, and
$n_{i\sigma}=c_{i\sigma}^{\dagger}c_{i\sigma}$ is the particle number
operator. The hopping amplitude alternates between $t_{\mathrm{h}}(1+\delta)$
and $t_{\mathrm{h}}(1-\delta)$ on neighboring bonds, where
$t_{\mathrm{h}}=1$ sets the energy unit; the dimerization strength
$0<\delta<1$ is fixed by the underlying Peierls distortion. $U$ is the
on-site Coulomb repulsion, and $\mu$ is the chemical potential, which we
fix at $\mu=U/2$ to enforce particle-hole symmetry at half filling
($N_{e}=L$ for a chain of length $L$). Throughout this work we set
$U=10.0$, $\delta=0.5$, and $L=12$, placing the system deep in the
Mott-insulating regime with a finite charge gap at equilibrium.

The system is driven by a laser pulse described by a time-dependent vector potential along the chain direction,
\begin{align}
A(t) = A_0 \exp\left[-\frac{(t-t_p)^2}{2t_d^2}\right] \cos\left[\Omega (t-t_p)\right],
\label{eq:pulse}
\end{align}
where $A_0$, $\Omega$, $t_p$, and $t_d$ denote the amplitude, frequency, center time, and width of the pulse, respectively. 
The pulse is incorporated into the Hamiltonian through the Peierls substitution
\begin{align}
c_{i\sigma}^{\dagger}c_{i+1,\sigma} + \mathrm{H.c.} \rightarrow e^{iA(t)} c_{i\sigma}^{\dagger}c_{i+1,\sigma} + \mathrm{H.c.},
\label{eq:peierls}
\end{align}
which couples the field uniformly to all bonds in the dipole approximation.
Unless otherwise noted, we set $t_{p}=8.0$ and $t_{d}=2.0$ throughout, so
that the pulse is well separated from the ground state prepared at $t=0$.

We employ the time-dependent exact diagonalization method based on the Lanczos algorithm to solve the time-dependent Schr\"odinger equation $i\partial_t |\Psi(t)\rangle = H(t)|\Psi(t)\rangle$. The ground state $|\Psi(0)\rangle$ of the equilibrium Hamiltonian is obtained via the standard Lanczos procedure. The time evolution is then performed using the time-dependent Lanczos scheme,
\begin{align}
|\Psi(t+\Delta t)\rangle \approx \sum_{l=1}^{M} e^{-i\epsilon_l \Delta t} |\Phi_l\rangle \langle\Phi_l|\Psi(t)\rangle,
\label{eq:time_evolution}
\end{align}
where $\epsilon_l$ and $|\Phi_l\rangle$ are the eigenvalues and eigenvectors of the tridiagonal (Krylov) matrix generated at time $t$ by $M$ Lanczos iterations, with $M\leq 100$ ensuring convergence. We use a time step $\Delta t = 0.01\,t_{\mathrm{h}}^{-1}$ and a chain length $L=12$ with periodic boundary conditions. All observables are computed as $\langle O(t)\rangle = \langle\Psi(t)|O|\Psi(t)\rangle$.

To characterize the equilibrium properties, we compute the density of states (DOS),
\begin{align}
\rho(\omega) = \sum_{i,\sigma} \sum_{n} 
    &|\langle n|c_{i\sigma}^\dagger|\Psi_0\rangle|^2 \delta(\omega - E_n + E_0)  \nonumber\\
   +&|\langle n|c_{i\sigma}^{     }|\Psi_0\rangle|^2 \delta(\omega + E_n - E_0)
   \label{eq:eqdos}
\end{align}
where $|n\rangle$ is an eigenstate of the Hamiltonian in Eq.\eqref{eq:eqH} with energy $E_n$, and $|\Psi_0\rangle$ is the ground state with energy $E_0$.
The linear absorption spectrum $\alpha(\omega)$ is evaluated within linear-response theory via the Kubo
formula
\begin{align}
\alpha(\omega) = -\frac{1}{\pi} \mathrm{Im} \left\langle \psi_0 \left| \hat{j} \frac{1}{\omega + i\eta - (H-E_0)} \hat{j} \right| \psi_0 \right\rangle,
\label{eq:labs}
\end{align}
where $\hat{j}$ is the current operator and a broadening $\eta = 0.1$ is used. For the Peierls--Hubbard model, current operator $\hat{j}$ takes the form  
\begin{align}
\hat{j} = i t_{\mathrm{h}} \sum_{i,\sigma} \left( c_{i\sigma}^{\dagger}c_{i+1,\sigma} - \mathrm{H.c.} \right) \left(1 + \delta(-1)^{i}\right).
\label{eq:current_operator}
\end{align}
\begin{figure*}[tp]
    \includegraphics[width=0.32\textwidth]{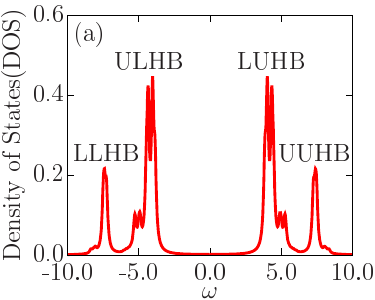}
    \includegraphics[width=0.32\textwidth]{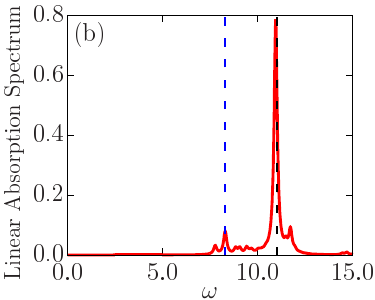}
    \includegraphics[width=0.32\textwidth]{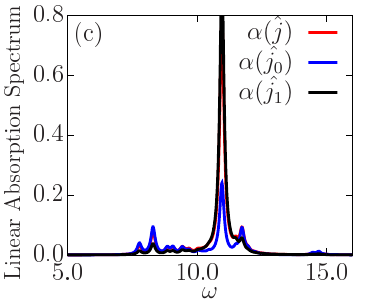}
\caption{(Color online) Equilibrium single-particle density of states and
linear optical absorption of the half-filled Peierls-Hubbard chain at
$U = 10.0$ and $\delta = 0.5$. (a) Density of states $\rho(\omega)$,
showing a finite charge gap and the Peierls-induced splitting of both
Hubbard bands with LLHB (ULHB) denotes the lower (upper) part of the
lower Hubbard band, and LUHB (UUHB) the lower (upper) part of the
upper Hubbard band. (b) Linear absorption spectrum
$\alpha(\omega)$ calculated from the full current operator in Eq.~\eqref{eq:labs};
the two dashed lines mark the resonant pump frequencies $\Omega = 8.3$
and $11.0$ selected for the non-equilibrium simulations. (c) Absorption
spectra calculated with the limiting current operators $\hat{j}_0$ and
$\hat{j}_1$, clarifying the inter-dimer and intra-dimer character of the
two optical excitations. The broadening factor is set to $\eta = 0.1$
throughout.}
\label{fig:eqdos} 
\end{figure*}
To elucidate the origin of different absorption peaks \cite{maeshima:prb2006}, we reconsider the current operator from two limits: the uniform limits without dimerization ($\delta = 0$), and the dimerization limit with $\delta = 1$ including only intra-dimer current,
\begin{align}
\hat{j}_0 &= i t_{\mathrm{h}} \sum_{i}\sum_{\sigma} \left( c_{i\sigma}^{\dagger}c_{i+1,\sigma} - \mathrm{H.c.} \right), \label{eq:j0} \\
\hat{j}_1 &= i t_{\mathrm{h}} \left(1 + \delta\right) \sum_{i\in \mathrm{even}}\sum_{\sigma} \left( c_{i\sigma}^{\dagger}c_{i+1,\sigma} - \mathrm{H.c.} \right) . \label{eq:j1} 
\end{align}
For the non-equilibrium analysis, we compute the time-dependent optical conductivity, double occupancy, kinetic energies.
The non-equilibrium single-particle spectral function is obtained by a forward Fourier transformation of the lesser Green's function \cite{werner:sd2016,kauch:prb2020,innerberger:epjp2020,blum:prb2025},
\begin{align}
      A_{\sigma}^<(\omega,t) = \sum_i \frac{1}{\pi} \mathrm{Im} \int_0^\infty e^{i\omega t_\mathrm{rel}} G_{ii\sigma}^<(t,t+t_\mathrm{rel}) dt_\mathrm{rel},
      \label{Eq:neqsp}
\end{align}
where the time cutoff is chosen as $t_\mathrm{rel} = 80.0$.
The equilibrium spectral function is shown as the non-equilibrium spectral function at time $t=0.0$ 
where there is no weight above the Fermi energy. As the system is driven out of equilibrium, the spectral weight in the LHB is transferred partially to UHB, and the UHB is split into two parts. 
Note, the non-equilibrium spectral function follows the sum rule,
\begin{align}
    \int_{-\infty}^{\infty} \omega A^{<}(\omega,t) d\omega = E(t),
\end{align}
where $E(t)$ is the time dependent total energy of the studied system. 

\section{Equilibrium Properties and Linear Absorption Spectrum}
\label{sec:equilibrium}
We first characterize the equilibrium electronic structure of the half-filled Peierls-Hubbard model at $U = 10.0$ and $\delta = 0.5$, deep in the Mott-insulating regime. 
Figure~\ref{fig:eqdos}(a) presents the zero-temperature density of states (DOS) $\rho(\omega)$, obtained via the Lanczos method. A finite charge gap \cite{xiez:prb2023} $\Delta_c \approx 7.70$ opens at the Fermi level ($E_F = 0$), confirming the insulating ground state and the spectrum is particle-hole symmetric about $E_F$. 
Owing to the Peierls dimerization, each Hubbard band splits into two subbands:
the lower Hubbard band (LHB) exhibits subpeaks centering approximately at
$\omega_{\mathrm{LLHB}}\approx-6.85$ and $\omega_{\mathrm{ULHB}}\approx-3.44$,
with their particle-hole counterparts in the upper Hubbard band (UHB) located at
$\omega_{\mathrm{LUHB}}\approx 3.44$ and $\omega_{\mathrm{UUHB}}\approx 6.85$.

The linear absorption spectrum $\alpha(\omega)$, computed within linear response theory [Eq.~\eqref{eq:labs}], is shown in Fig.~\ref{fig:eqdos}(b). 
It displays two well-resolved
one-photon resonances, at $\omega\approx 8.3$ and $11.0$, which we adopt as the
pump frequencies for the non-equilibrium study of Sec.~\ref{sec:non_equilibrium}.
The motivation for this choice is physical rather than merely spectral: previous studies of
dimerized Mott insulators \cite{maeshima:prb2006} have established that the optical absorption of such
systems is organized around two microscopically distinct classes of
charge-transfer (CT) excitations - an inter-dimer CT state belonging to the
dispersive doublon--holon continuum, and an exciton-like intra-dimer CT state
near $\omega\approx U$. 
The two resonances are the counterparts of these two channels in our model.
Specifically, the lower-energy peak lies just above the charge gap
$\Delta_c$ and, subject to the even--odd parity selection rules
~\cite{shaocan:prb2024}, predominantly reflects the dipole-allowed one-photon transition
across the Mott gap, namely $\mathrm{ULHB}\rightarrow\mathrm{LUHB}$.
This assignment is broadly consistent with the corresponding
subband-center separation,
$\omega_{\mathrm{LUHB}}-\omega_{\mathrm{ULHB}}\approx 6.88$,
once the finite bandwidths of the subbands are taken into account.
The higher-energy peak at $\omega\approx 11.0$ lies well below the
outermost subband-center separation
$\omega_{\mathrm{UUHB}}-\omega_{\mathrm{LLHB}}\approx 13.70$,
and is instead consistent with dipole-allowed one-photon transitions
between inner and outer subbands, such as
$\mathrm{ULHB}\rightarrow\mathrm{UUHB}$ and
$\mathrm{LLHB}\rightarrow\mathrm{LUHB}$, both characterized by a
subband-center separation of approximately $10.29$.
These assignments identify the leading one-photon channels
contributing to the equilibrium linear absorption; they do not imply
that a finite pump pulse can change only the spectral weights of the
corresponding subbands.

The assignment of the two resonances to distinct inter-dimer and
intra-dimer channels is directly supported by evaluating the absorption
spectrum with the limiting current operators $\hat{j}_0$ and
$\hat{j}_1$ defined in Eqs.~\eqref{eq:j0}-\eqref{eq:j1}. In the uniform limit
($\delta=0$), $\hat{j}_0$ describes charge motion on equivalent bonds
and thus captures the itinerant character relevant to transport,
whereas $\hat{j}_1$ retains only the intra-dimer current in the dimer
limit ($\delta=1$).
As shown in
Fig.~\ref{fig:eqdos}(c), the low-frequency peak near $\omega\approx 8.3$ is reproduced
predominantly by $\alpha_0(\omega)$, whereas the high-frequency peak near
$\omega\approx 11.0$ is captured mainly by $\alpha_1(\omega)$. The two pump frequencies
selected above thus couple selectively to the two charge-transfer channels
identified in Ref.~\cite{maeshima:prb2006}: the low-frequency
resonance probes the Mott gap through the inter-dimer channel, while the
high-frequency resonance reflects the intra-dimer character of the excitation.

\section{Non-Equilibrium Dynamics}
\label{sec:non_equilibrium}
\begin{figure*}[tp]
\includegraphics[angle=-0,width=0.24\textwidth]{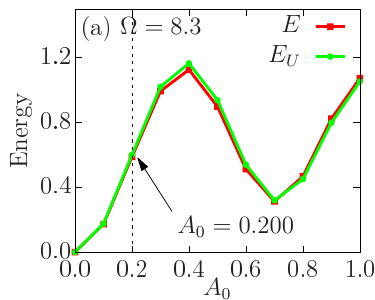}
\includegraphics[angle=-0,width=0.24\textwidth]{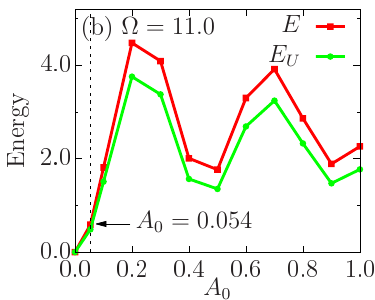}
\includegraphics[angle=-0,width=0.24\textwidth]{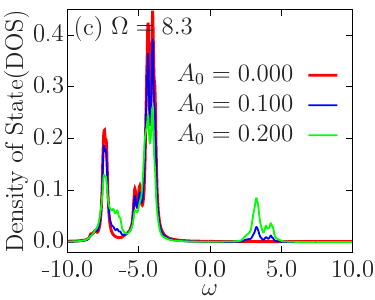}
\includegraphics[angle=-0,width=0.24\textwidth]{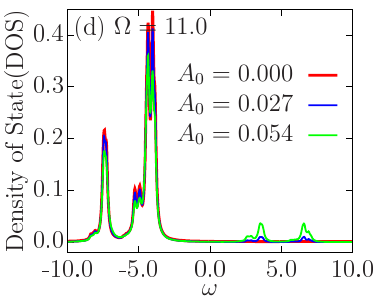}
\caption{(Color online) (a,b) Absorbed total energy $\Delta E$ and Coulomb interaction energy $\Delta E_U$ after the laser pulse as functions of the pump amplitude $A_0$ for $\Omega=8.3$ (a) and $\Omega=11.0$ (b). The energy is evaluated after the pulse, when the Hamiltonian is time independent and the total energy is conserved. The dashed lines mark the isoenergetic condition  $\Delta E(\Omega=11.0,A_0=0.054)=\Delta E(\Omega=8.3,A_0 = 0.2) \approx 0.59$.
(c,d) Corresponding nonequilibrium occupied spectral function $A^{<}(\omega,t)$ after photoexcitation for $\Omega=8.3$ (c) and $\Omega=11.0$ (d), resolving the spectral-weight transfer among the four Hubbard subbands. For $\Omega=8.3$ the added weight accumulates
exclusively in the LUHB, while both the ULHB and the LLHB are depleted. For $\Omega=11.0$ the weight is transferred into both the LUHB and the UUHB,
mirroring the two-channel assignment of the equilibrium absorption peak.}
\label{fig:eabs}
\end{figure*}

\subsection{Overall Energy Absorption}
\label{sec:overall_energy_absorption}
In general, resonant laser driving injects energy into the equilibrium ground
state, and the amount of absorbed energy is the most basic characterization of
the photoexcited state. We therefore first examine the total energy after the
pulse as a function of the pump amplitude $A_0$ for the two representative
frequencies. The absorbed energy $\Delta E=E(t_{\mathrm{end}})-E_0$ is evaluated
at a time $t_{\mathrm{end}}$ after the pulse, when the Hamiltonian is again time
independent, so that the total energy is conserved and provides a well-defined
measure of the excitation energy.

Figure~\ref{fig:eabs}(a,b) shows the absorbed energy $\Delta E$ as a function of $A_0$ for
the two representative frequencies. For the low-frequency pump $\Omega=8.3$
[Fig.~\ref{fig:eabs}(a)], $\Delta E$ grows smoothly and monotonically with $A_0$ up to
$A_0\approx 0.4$, beyond which the absorption becomes nonlinear and
non-monotonic. For the high-frequency pump $\Omega=11.0$ [Fig.~\ref{fig:eabs}(b)], $\Delta E$
rises much more rapidly already at small $A_0$---consistent with the larger
linear absorption weight at this frequency---and reaches a plateau around
$A_0\approx 0.2$, with a similarly non-monotonic structure at larger amplitudes.
The key observation is that, at any fixed $A_0$, the two pulses deposit
markedly different amounts of energy.

To compare the two excitation channels on equal footing, one must account for
the different linear absorption weights at the two frequencies: at a fixed pump
amplitude $A_0$, the two pulses deposit different amounts of energy, so that any
difference in the subsequent dynamics could trivially reflect the excitation
density rather than the microscopic nature of the excited states. We therefore
adopt an isoenergetic protocol. For the low-frequency pump $\Omega=8.3$ we
choose $A_0=0.2$, which lies well inside the linear-response regime
[Fig.~\ref{fig:eabs}(a)], and record the post-pulse energy $\Delta E$. For the high-frequency
pump $\Omega=11.0$ we then tune the amplitude until the post-pulse energy
matches this value, $\Delta E(\Omega=11.0,A_0)=\Delta E(\Omega=8.3,0.2) = 0.59$, which
is achieved at $A_0 = 0.054$ [dashed line in Fig.~\ref{fig:eabs}(b)]. 
Unless otherwise stated, all real-time results presented below are obtained with these matched
parameter sets, $(\Omega,A_0)=(8.3,0.200)$ and $(11.0,0.054)$, 
so that the
contrasting dynamics discussed in the remainder of Sec.~\ref{sec:non_equilibrium} can be attributed to the
distinct microscopic character of the two photoexcited states, rather than to a
difference in the absorbed energy.
By inspecting the after-pulse absorbed Coulomb interaction energy as a function of time, which show similar behavior with the total energy, we conclude that the injected energy  is mainly stored in the non-equilibrium system by creating doublons, resulting in enhancement of the photoinduced doublon population for both $\Omega=8.3, 11.0$.

To connect the absorbed energy to the underlying electronic processes,
we compute the nonequilibrium spectral function after the pulse, shown
in Fig.~\ref{fig:eabs}(c,d), and interpret the spectral-weight redistribution using
the subband structure established in the equilibrium DOS
[Fig.~\ref{fig:eqdos}(a)]. In both cases, spectral weight is transferred from the
LHB to the UHB, but the
subband-resolved changes depend on the pump frequency. 
For the
low-frequency excitation $\Omega=8.3$, the dominant transfer is
$\mathrm{ULHB}\rightarrow\mathrm{LUHB}$, accompanied by an additional
depletion of the LLHB. This leading channel connects the inner
subbands across the Mott gap and corresponds to the low-energy
one-photon resonance in Fig.\ref{fig:eqdos}(b): the subband-center separation
$\omega_{\mathrm{LUHB}}-\omega_{\mathrm{ULHB}}\approx 6.88$ is
consistent with $\omega\approx 8.3$ once the finite subband widths are
taken into account. 
For $\Omega=11.0$, the observed spectral-weight redistribution is
consistent with the activation of both $\mathrm{LLHB}\rightarrow\mathrm{LUHB}$ and
$\mathrm{ULHB}\rightarrow\mathrm{UUHB}$ : the LLHB and ULHB are
depleted, while spectral weight accumulates in the LUHB and UUHB.
Both channels connect inner and outer subbands and have the same
subband-center separation of approximately $10.29$, providing a
consistent interpretation of the high-energy one-photon resonance at
$\omega\approx 11.0$. 
The occupied spectral function therefore establishes a
direct connection with the equilibrium electronic structure: the
low-frequency pump predominantly activates the Mott-gap, inter-dimer
channel, whereas the high-frequency pump activates the two
inner--outer-subband transitions associated with the intra-dimer
channel.

These distinct spectral-weight transfer pathways demonstrate that the
nature of the initial photoexcitation is frequency-selective. The
low-frequency excitation creates doublon--holon pairs that can acquire
mobility between neighboring dimers, providing a microscopic route
toward coherent metallization. The high-frequency excitation, by
contrast, predominantly generates local charge configurations that
remain largely localized, favoring thermalization within the
insulating manifold. This contrast sets the stage for the real-time
analysis of the frequency-dependent dynamics presented in the
following sections.

\subsection{Kinetic Energy Decomposition and Photoinduced Metallization}
\label{sec:kinetic_decomposition}
\begin{figure}[t]
\includegraphics[angle=-0,width=0.23\textwidth]{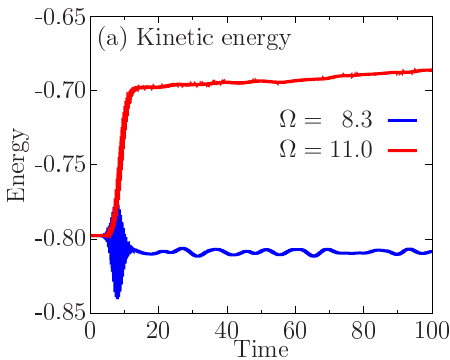}
\includegraphics[angle=-0,width=0.23\textwidth]{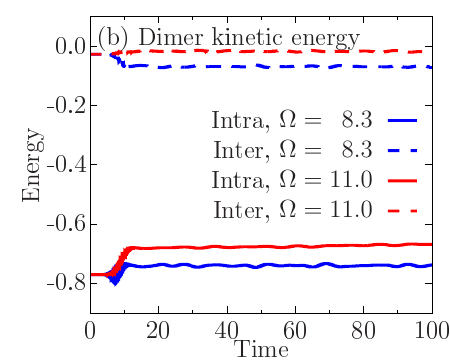}
\caption{(Color online) Time evolution of the kinetic energy per site and its
decomposition following photoexcitation with the isoenergetic parameter
sets $(\Omega,A_0)=(8.3,0.200)$ and $(11.0,0.054)$, corresponding to
the low- and high-frequency pumps, respectively. The two pulses deposit
the same total energy.
(a) Kinetic energy $E_{\mathrm{kin}}(t)$ per site.
(b) Inter-dimer and intra-dimer kinetic energies, $E_{\mathrm{kin}}^{\mathrm{inter}}(t)$ and $E_{\mathrm{kin}}^{\mathrm{intra}}(t)$.
}
\label{fig:ek_split}
\end{figure}
To identify the microscopic origin of the frequency-selective
non-equilibrium pathways, we analyze the time evolution of the
kinetic energy and its decomposition, following the approach
established for the quarter-filled Peierls--Hubbard model by Shao
et al.~\cite{shaocan:prb2024}, where photoinduced metallization was linked
to the enhancement of the inter-dimer kinetic energy. We apply the
same diagnostic to the present half-filled case, decomposing the
kinetic energy into the strong- and weak-bond contributions
$E_{\mathrm{kin}}^{\mathrm{intra}}(t)$ and
$E_{\mathrm{kin}}^{\mathrm{inter}}(t)$ defined in
Eq.~\eqref{eq:ekin_split}.

Figure~\ref{fig:ek_split}(a) shows the kinetic energy per site $E_{\mathrm{kin}}(t)$ for the two isoenergetic parameter sets $(\Omega,A_0)=(8.3,0.200)$ and $(11.0,0.054)$.
The two pulses drive the kinetic energy in opposite directions: for $\Omega=8.3$, $E_{\mathrm{kin}}$
decreases slightly (its magnitude grows weakly), whereas for
$\Omega=11.0$ it increases appreciably (its magnitude is clearly
reduced). This difference is resolved by decomposing the
kinetic energy into the contributions of the strong (even-index,
intra-dimer) and weak (odd-index, inter-dimer) bonds,
\begin{align}
E_{\mathrm{kin}}^{\mathrm{intra}}(t) & =-t_\mathrm{h}(1+\delta)
\sum_{i\in\mathrm{even},\sigma}
\langle c^{\dagger}_{i\sigma}c_{i+1,\sigma}
+\mathrm{H.c.}\rangle / L, \nonumber\\
E_{\mathrm{kin}}^{\mathrm{inter}}(t) & =-t_\mathrm{h}(1-\delta)
\sum_{i\in\mathrm{odd},\sigma}
\langle c^{\dagger}_{i\sigma}c_{i+1,\sigma}
+\mathrm{H.c.}\rangle / L,
\label{eq:ekin_split}
\end{align}
such that
$E_{\mathrm{kin}}=E_{\mathrm{kin}}^{\mathrm{intra}}
+E_{\mathrm{kin}}^{\mathrm{inter}}$, shown in
Fig.~\ref{fig:ek_split}(b).
The rationale for this
decomposition is that the strong bonds always carry a large
intra-dimer kinetic energy, irrespective of whether the photoinduced
carriers are itinerant. The conducting character is instead
controlled by the inter-dimer channel, whose enhancement signals
coherent charge motion between dimers. For $\Omega=8.3$, the
inter-dimer kinetic energy is substantially enhanced (more negative
values) after the pulse. The intra-dimer contribution is reduced
but remains large, so that the dominant change is precisely the
activation of the inter-dimer channel. Photoinduced doublon--holon
excitations thus acquire appreciable mobility between neighboring
dimers, providing the microscopic kinetic pathway for a photoinduced
metallic response \cite{shaocan:prb2024}. For $\Omega=11.0$, in contrast, the inter-dimer
kinetic energy becomes less negative than in equilibrium: the weak
inter-dimer delocalization already present in the ground state is
reduced rather than enhanced. The intra-dimer contribution is
likewise reduced but remains large, and the absorbed energy is
deposited mainly into local charge configurations on the strong
bonds.

\begin{figure}[tp]
\includegraphics[angle=-0,width=0.23\textwidth]{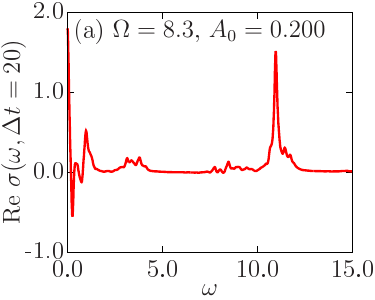}
\includegraphics[angle=-0,width=0.23\textwidth]{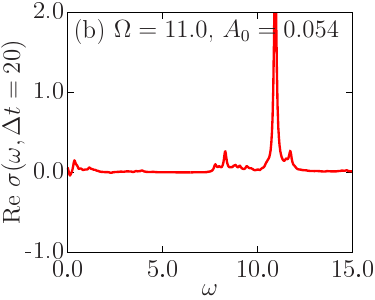}
\caption{(Color online) Real part of the nonequilibrium optical
conductivity, $\mathrm{Re}\,\sigma(\omega,\Delta t)$, evaluated at the
probe delay $\Delta t=20.0$ following photoexcitation with the
isoenergetic parameter sets $(\Omega,A_0)=(8.3,0.200)$ (a) and
$(11.0,0.054)$ (b). The two pulses deposit the same total energy. For
the low-frequency pump, spectral weight is transferred toward the
low-energy region, indicating the emergence of mobile photoinduced
carriers and a tendency toward a metallic, Drude-like response. In
contrast, for the high-frequency pump, the low-energy optical weight
remains weak, showing that the photoinduced doublon--holon excitations
do not form a coherent conducting channel. This contrast links the metallic response to coherent inter-dimer charge motion rather than to doublon production alone.}
\label{fig:opt_cond}
\end{figure}

The above kinetic-energy analysis is further corroborated by the non-equilibrium optical conductivity \cite{lenarcic:prb2014} $\sigma(\omega,\Delta t)$ shown in Fig.~\ref{fig:opt_cond}. At the probe delay $\Delta t=20.0$, the low-frequency excitation $\Omega=8.3$ leads to a clear transfer of spectral weight toward the low-energy region, which is the hallmark of mobile photoinduced carriers and a tendency toward a metallic (Drude-like) response. For the high-frequency excitation $\Omega=11.0$, in contrast, the low-frequency optical weight remains weak, showing that the photoinduced doublon--holon excitations do not form a coherent conducting channel. 
The key distinction is therefore not whether doublons are created, but whether they participate in coherent inter-dimer charge motion.
Taken together, the kinetic-energy decomposition and the optical conductivity consistently establish that the low-frequency excitation drives the system toward a coherent metallic state, whereas the high-frequency excitation predominantly generates localized, excitonic-like excitations that eventually thermalize within the insulating phase.

\subsection{Local Dimer Configurations and Exciton Dynamics}
\label{sec:local_dimer_configurations}

\begin{figure}[t]
\includegraphics[angle=-0,width=0.23\textwidth]{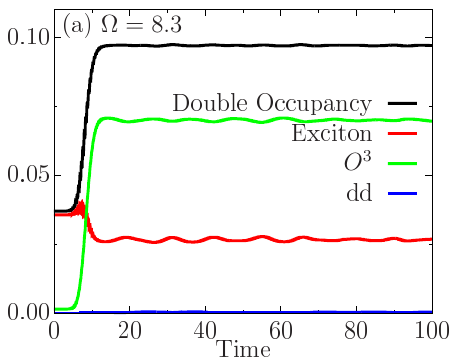}
\includegraphics[angle=-0,width=0.23\textwidth]{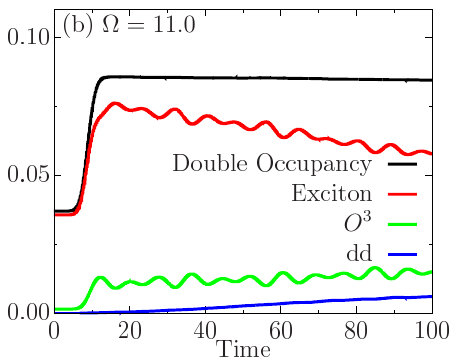}
\caption{(Color online) Time evolution of the local dimer configurations
for the isoenergetic parameter sets $(\Omega,A_0)=(8.3,0.200)$ (a) and
$(11.0,0.054)$ (b), with $\delta=0.5$. The two pulses deposit the same
total energy. The black curve denotes the double occupancy $D(t)$. The
red curve denotes the excitonic configuration, in which one site of a
dimer is doubly occupied and the other is empty. The green curve labeled
$O^3$ corresponds to a dimer configuration with one doubly occupied
site and one singly occupied site. By particle--hole symmetry, it is
related to the configuration with one empty site and one singly
occupied site. The blue curve labeled $dd$ represents the
configuration in which both sites of a dimer are doubly occupied and is
particle--hole symmetric to the configuration in which both sites are
empty. Both pumps generate doubly occupied sites, but the resulting
local configurations and their subsequent evolution are qualitatively
different: the low-frequency pump favors mobile inter-dimer charge
configurations, whereas the high-frequency pump produces localized
excitons that subsequently convert into $dd$ configurations.}
\label{fig:dimer_conf}
\end{figure}

To resolve the microscopic local processes underlying the two
non-equilibrium pathways, we monitor the time evolution of the
probabilities of the relevant local dimer configurations after
photoexcitation. Figure~\ref{fig:dimer_conf} shows,
for the two representative pump frequencies $\Omega=8.3$ and
$\Omega=11.0$, the time evolution of double occupancy $D(t)$ and the probability of three local configurations:
the excitonic configuration ($|\uparrow\downarrow, 0\rangle$), in which one site of a dimer
is doubly occupied and the other site is empty,
the $O^3$ configuration ($|\uparrow\downarrow, \uparrow\rangle$), in which one site is doubly
occupied and the other singly occupied, and
the $dd$ configuration ($|\uparrow\downarrow, \uparrow\downarrow\rangle$), in which both sites of a dimer
are doubly occupied.
By particle-hole symmetry, the $O^3$ configuration is related to
the configuration with one empty site and one singly occupied site with opposite spin,
while the $dd$ configuration is related to the configuration with
both sites empty.

For the low-frequency excitation $\Omega=8.3$
[Fig.~\ref{fig:dimer_conf}(a)], the double occupancy
increases after the pump, confirming the creation of
doublon--holon pairs. At the same time, the excitonic
configuration decreases, while the $O^3$ probability increases.
The $dd$ probability remains essentially zero throughout the
dynamics. This behavior is consistent with the inter-dimer
charge-transfer character of the low-frequency excitation:
the photoinduced doublons are not created as localized
intra-dimer excitons, but rather as mobile carriers that
participate in inter-dimer charge motion.
After the pulse, the excitonic component remains suppressed
and the $O^3$ probability stays enhanced, indicating that
the system has settled into a stable non-equilibrium state
with mobile doublon-holon pairs.

The high-frequency excitation $\Omega=11.0$
[Fig.~\ref{fig:dimer_conf}(b)] exhibits a qualitatively
different sequence. During the pulse, the double occupancy and
the excitonic configuration both increase and remain approximately
equal, which is the expected signature of intra-dimer
charge-transfer excitations: each absorbed photon converts a
local spin singlet on a strong bond into a localized exciton
with one doubly occupied and one empty site.
After the pulse, however, the double occupancy remains essentially
constant, while the excitonic probability decreases and the
$dd$ probability grows. 
This post-pulse redistribution reflects the coherent, nonlinear nature of
the intra-dimer excitation channel: the localized excitons are not
eigenstates of the post-pulse Hamiltonian, as we analyze in detail below.

To identify the microscopic origin of this conversion, we perform an
eigenstate decomposition of the post-pulse state on a smaller, fully
diagonalizable cluster (Appendix~\ref{app:mechanism}). This analysis
attributes the conversion to quantum interference within the
two-photon manifold: the manifold contains two near-degenerate
eigenstates, of predominantly excitonic and $dd$ character,
respectively, whose coherent superposition transfers weight from the
excitonic to the $dd$ component while conserving the total numbers of
doublons and holons---consistent with the observed plateau of $D(t)$
in Fig.~\ref{fig:dimer_conf}(b).
The $dd$ configuration, with both doublons residing on the same
dimer and the two holons left on other sites in a particle-hole-symmetric
arrangement, is a highly local, high-energy object; the conversion
therefore traps the photoinduced charge excitations in a localized form
and prevents them from contributing to coherent inter-dimer transport.

The contrast between the two frequencies is therefore
twofold. First, the low-frequency excitation produces
mobile doublons that stabilize in the $O^3$ inter-dimer
channel, whereas the high-frequency excitation produces
localized excitons. 
Second, after the pulse, the high-frequency excitation converts its
excitonic population into inert $dd$ configurations through quantum
interference within the two-photon manifold, while the low-frequency
excitation maintains a stable mobile population.
These local configuration dynamics provide a real-space picture of why
the low-frequency excitation favors metallization, whereas
the high-frequency excitation drives the system toward a
localized and eventually thermalized insulating state.

\subsection{Doublon--Holon Correlation and the Real-Space Picture of Metallization}
\label{sec:doublon_holon_correlation}
Finally, we examine the real-space correlation between doublons and
holons, which provides a direct probe of whether the photoinduced
charge excitations can separate and move coherently through the
lattice. To this end, we compute the time-dependent connected
doublon--holon correlation function~\cite{rincon:prb2021}
\begin{align}
C_{\mathrm{dh}}(r,t) = \langle d_i h_j + h_i d_j \rangle
- \langle d_i \rangle \langle h_j \rangle
- \langle h_i \rangle \langle d_j \rangle,
\label{eq:cdh}
\end{align}
where $r=|i-j|$ denotes the distance between a doubly occupied site $i$
and an empty site $j$, the expectation value is taken over
$|\Psi(t)\rangle$, and $d_i = n_{i\uparrow} n_{i\downarrow}$ and
$h_i = (1-n_{i\uparrow})(1-n_{i\downarrow})$ are the doublon and
holon number operators at site $i$.

\begin{figure}[t]
\includegraphics[angle=-0,width=0.48\textwidth]{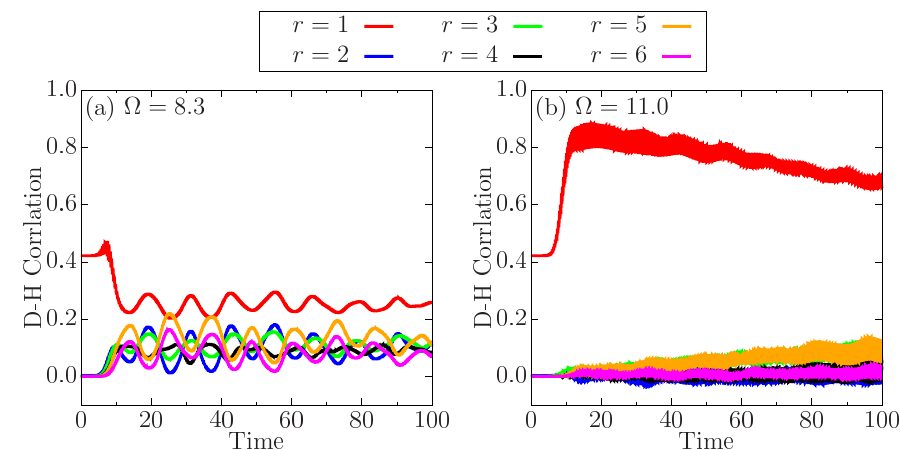}
\caption{(Color online) Time evolution of the doublon-holon correlation
function $C_{\mathrm{dh}}(r,t)$ for different separations $r$, obtained
with the isoenergetic parameter sets $(\Omega,A_0)=(8.3,0.200)$ (a) and
$(11.0,0.054)$ (b). The two pulses deposit the same total energy. Here
$r$ denotes the distance between a doubly occupied site and an empty
site, and $C_{\mathrm{dh}}(r,t)$ characterizes the spatial correlation
between doublons and holons. For the low-frequency pump, pronounced
long-range correlations develop after the pulse, indicating that the
photoinduced doublon--holon pairs separate across dimers and acquire
coherent inter-dimer mobility. In contrast, for the high-frequency
pump, the correlation remains dominated by short-distance components
and the long-range weight stays weak, showing that the photoinduced
pairs remain localized or incoherent. This contrast provides
real-space evidence that the low-frequency pump drives the system
toward a metallic state, whereas the high-frequency pump favors
localized insulating dynamics.}
\label{fig:dh_corr}
\end{figure}

Figure~\ref{fig:dh_corr} shows the time evolution of
$C_{\mathrm{dh}}(r,t)$ for several distances $r$ at the two
representative pump frequencies $\Omega=8.3$ and $\Omega=11.0$. For
the low-frequency excitation $\Omega=8.3$
[Fig.~\ref{fig:dh_corr}(a)], the correlation function develops
pronounced weight at finite and relatively large distances after the
pump. This indicates that doublons and holons are not confined to
the same dimer but can separate and move independently across the
lattice. The growth of long-range doublon--holon correlations is
the real-space signature of mobile photoinduced carriers and is
fully consistent with the enhanced inter-dimer kinetic energy and
the low-energy optical weight discussed above. In this regime, the
doublon--holon pairs form a coherent conducting channel, driving
the system toward a photoinduced metallic state.

In stark contrast, for the high-frequency excitation $\Omega=11.0$
[Fig.~\ref{fig:dh_corr}(b)], the correlation function remains
dominated by short-distance components ($r=1$), and the long-range weight ($r=2,\cdots,6$)
stays weak throughout the time evolution. The doublon and holon
therefore remain closely bound or localized, which is the expected
behavior for intra-dimer excitonic excitations. This real-space
picture agrees with the absence of a low-energy Drude-like response
in the optical conductivity and with the post-pulse conversion of
excitons into inert $dd$ configurations. The high-frequency
excitation thus generates localized charge fluctuations that cannot
support coherent transport and eventually thermalize within the
insulating manifold.

Taken together, the doublon--holon correlation function provides a
unified real-space interpretation of the frequency-selective
dynamics: the low-frequency pump liberates doublon--holon pairs
that propagate coherently over multiple dimers, whereas the
high-frequency pump creates localized excitonic pairs that remain
short-ranged and insulating. This completes the microscopic picture
in which the nature of the initial photoexcitation dictates whether
the system evolves toward a metal or remains an insulator.

\section{Conclusion}
\label{sec:concl}

In summary, we have performed a systematic time-dependent exact-diagonalization study of the half-filled one-dimensional Peierls-Hubbard model driven by resonant laser pulses. By comparing the non-equilibrium responses at two representative frequencies, $\Omega=8.3$ and $\Omega=11.0$, which correspond to the two dominant peaks in the equilibrium linear absorption spectrum, we have established a frequency-selective switching between coherent metallization and localized insulating relaxation.

Our central finding is that the nature of the initial photoexcitation dictates the subsequent non-equilibrium pathway. The low-frequency excitation $\Omega=8.3$, which primarily probes the Mott gap and the inter-dimer charge-transfer channel, generates doublon--holon pairs that acquire appreciable inter-dimer mobility. This is manifested in the enhancement of the inter-dimer kinetic energy, the growth of long-range doublon--holon correlations, and the transfer of spectral weight toward low energies in the non-equilibrium optical conductivity. 
These signatures collectively provide a consistent kinetic, spectroscopic,
and real-space picture of a photoinduced metallic state. 
In contrast, the high-frequency excitation $\Omega=11.0$, dominated by intra-dimer charge transfer, creates localized excitonic configurations. 
Although doublons are produced in both cases, the high-frequency excitation does not activate coherent inter-dimer transport. 
Instead, after the pulse, the localized excitons convert into inert
$dd$ configurations while the double occupancy remains approximately
constant---an effect that our eigenstate analysis on a smaller cluster
attributes to quantum interference between two near-degenerate
two-photon excited states (Appendix~\ref{app:mechanism}).
These states are themselves populated during the
pulse through sequential one-photon absorption rather than a simultaneous
two-photon process (Appendix~\ref{app:twophoton}). The system therefore remains an insulator
and eventually thermalizes within the insulating manifold.

Our results deliver a clear physical message: doublon production
alone is not sufficient for photoinduced metallization, coherent
inter-dimer charge motion is the essential ingredient. 
These findings establish the pump frequency as a selective
switch between distinct nonequilibrium pathways and provide a microscopic
blueprint for optically controlling correlated insulators.

A natural question raised by our results concerns the ultimate fate of the mobile doublon-holon pairs generated by low-frequency excitation. Recent theoretical work has demonstrated that photodoped Mott insulators can host unconventional doublon-holon pairing states with quasi-long-range correlations, signaling Mott exciton condensation \cite{ueda:prb2026}. Our observation of growing long-range 
$C_{dh}(r,t)$ under low-frequency excitation is consistent with the dynamical formation of such a paired state, suggesting that the photoinduced metallization we observe may be a precursor to a Mott excitonic condensate. 

\appendix
\section{Loschmidt amplitude}
\label{app:loschmidt}
\setcounter{equation}{0}
\renewcommand\theequation{A\arabic{equation}}
\setcounter{figure}{0}
\renewcommand\thefigure{A\arabic{figure}}
Whether a pump pulse drives the system beyond the one-photon regime is
not determined by the field amplitude alone, but by the photon-number
content of the resulting photoexcited state, which depends on the
resonance structure of the excitation spectrum and the pulse bandwidth.
Here we resolve this photon-number composition directly through the
Loschmidt energy distribution~\cite{kennes:prb2020,maislinger:prb2022,okamoto:sr2021},
\begin{equation}
\label{eq:loschmidt}
     L(\omega, t) = \sum_{n}|\langle E_n|\Psi(t)\rangle|^2 \delta[\omega - (E_n - E_0)]
\end{equation}
where $|E_{n}\rangle$ and $E_{n}$ denote the eigenstates and
eigenenergies of the static Hamiltonian, with $E_{0}$ the ground-state
energy, and $|\Psi(t)\rangle$ is the time-evolved state. Once the pulse
has decayed, $H(t)=H(0)$, the weights
$|\langle E_{n}|\Psi(t)\rangle|^{2}$ become time independent, and
$L(\omega,t)$ reduces to a stationary distribution $L(\omega)$; in
practice we evaluate it at the representative post-pulse time
$t=16.0$.

\begin{figure}[t]
\includegraphics[angle=-0,width=0.23\textwidth]{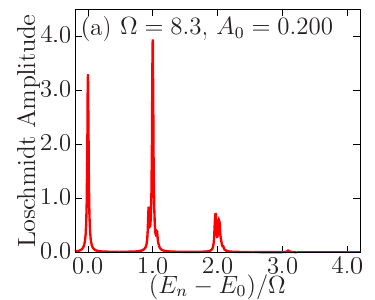}
\includegraphics[angle=-0,width=0.23\textwidth]{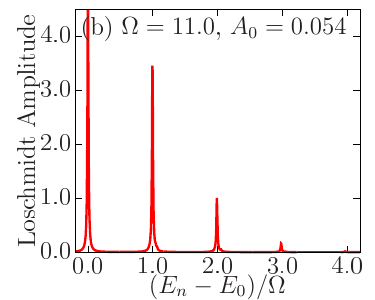}
\caption{(Color online) Loschmidt energy distribution $L(\omega)$
[Eq.~(\ref{eq:loschmidt})] of the photoexcited state, evaluated at a
post-pulse time $t$ when the Hamiltonian has become time independent and
$L(\omega,t)$ no longer depends on $t$, for the two isoenergetic
parameter sets (a)~$(\Omega,A_0)=(8.3,0.200)$ and
(b)~$(\Omega,A_0)=(11.0,0.054)$. The horizontal axis gives the
excitation energy in units of the pump frequency, so that peaks at
integer values of $(E_n-E_0)/\Omega$ correspond to the absorption of
$m$ photons. For $\Omega=8.3$ the spectral weight is concentrated in
the one- and two-photon sectors, whereas for $\Omega=11.0$ an
additional, weaker three-photon peak is resolved. A broadening
$\eta=0.1$ is used.
}
\label{fig:los}
\end{figure}

Figure~\ref{fig:los} shows $L(\omega)$ for the two isoenergetic
parameter sets, with the excitation energy measured in units of the
pump frequency. Peaks at integer values $(E_{n}-E_{0})/\Omega=m$
correspond to the absorption of $m$ photons. For
$(\Omega,A_0)=(8.3,0.200)$ [Fig.~\ref{fig:los}(a)] the weight is
concentrated in the $m=0$, $1$, and $2$ sectors. For
$(\Omega,A_0)=(11.0,0.054)$ [Fig.~\ref{fig:los}(b)] an
additional, weaker $m=3$ peak is resolved, while the dominant weight
remains in the one- and two-photon sectors. 
How these multi-photon states are populated while the field
is on is clarified in Appendix~\ref{app:twophoton}. The finite
two-photon weight populated by the high-frequency pump contains the
near-degenerate state pair whose interference drives the
exciton-to-$dd$ conversion analyzed in Appendix~\ref{app:mechanism}.

\section{Sequential versus simultaneous two-photon absorption}
\label{app:twophoton}
\setcounter{equation}{0}
\renewcommand\theequation{B\arabic{equation}}
\setcounter{figure}{0}
\renewcommand\thefigure{B\arabic{figure}}
\begin{figure}[t]
\includegraphics[angle=-0,width=0.46\textwidth]{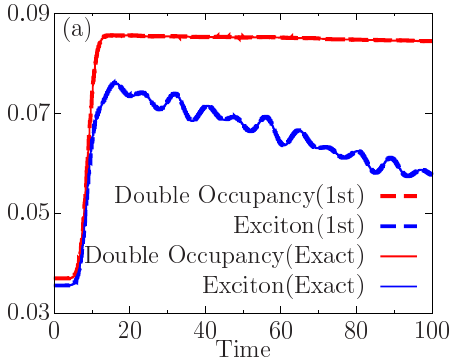}
\caption{(Color online) Comparison of the time evolution obtained with the
full Peierls phase factor and with the phase factor truncated at first order
in $A(t)$, for $\Omega = 11.0$ and $A_{0} = 0.054$. 
Shown are the double occupancy, the intra-dimer exciton
population, the $O^{3}$ population, and the dd population. 
The quantitative agreement between the two evolutions demonstrates that the nonlinear
absorption - including the subsequent exciton-to-dd conversion - is
captured entirely by iterated sequential one-photon processes, the
simultaneous diamagnetic two-photon vertex is negligible for the parameters
used.}
\label{fig:taylor}
\end{figure}
The Loschmidt distribution of Appendix~\ref{app:loschmidt} shows that
the high-frequency pump populates a finite two-photon sector. Here we
clarify how these two-photon states are populated while the laser
field is on. Two routes contribute at second order in the field
amplitude: \emph{sequential} absorption, in which the system absorbs
one photon into an intermediate one-photon state and subsequently a
second photon, and \emph{simultaneous} absorption, in which the system
couples directly to $A^{2}(t)$ through a single second-order vertex.
For a finite-bandwidth pulse the two routes are not strictly
separable, our aim is therefore an operational criterion, in the sense
of perturbative order counting, that identifies which route dominates.

The field enters through the Peierls substitution. Expanding the bond phase,
$e^{iA(t)} = 1 + iA(t) - \tfrac{1}{2}A^{2}(t) + \cdots$, gives
$H(t) = H_{0} + V(t)$ with
\begin{equation}
V(t) = -\hat{I}_{x} A(t) - \frac{1}{2}\hat{K}_{x} A^{2}(t) + \cdots ,
\label{eq:Vexpansion}
\end{equation}
where $\hat{I}_{x}$ is the current operator and $\hat{K}_{x}$ the
kinetic-energy operator along the field direction, this is the same expansion
structure as in Ref.~\cite{okamoto:sr2021}. 
The term linear in $A(t)$ is the
one-photon (paramagnetic) vertex, while the quadratic term is the
second-order (diamagnetic) vertex. 
A first-order truncation retains only the
one-photon vertex, so that all absorption proceeds through iterated
sequential one-photon processes. 
A second-order truncation additionally
contains the diamagnetic vertex, mixed with products of two one-photon
vertices; hence a failure of the first-order truncation would establish the
need for second-order terms without isolating the simultaneous channel. The
criterion is thus one-sided but sufficient: if the first-order truncation
already reproduces the dynamics, the simultaneous channel is negligible and
the absorption is classified as sequential.

Operationally, we repeat the time evolution with the Peierls phase factor
truncated at first order, $e^{iA(t)} \rightarrow 1 + iA(t)$, and compare it
with the full evolution, monitoring the double occupancy, the intra-dimer
exciton population, and the $dd$ population. As shown in Fig.~\ref{fig:taylor},
the first-order truncation reproduces the full evolution quantitatively, both
for the absorbed doublon density during the pulse and for the post-pulse
growth of the $dd$ population. We therefore conclude that for $\Omega = 11.0$
and $A_{0} = 0.054$ the two-photon states are populated through sequential
one-photon absorption, while the simultaneous two-photon channel is
negligible.

Two caveats apply. First, the expansion requires $|A(t)|\ll1$, which
is well satisfied here ($|A(t)|\le A_{0}=0.054$) but restricts the
criterion to the weak-to-intermediate driving regime. At stronger fields we
rely on the full time evolution. Second, the finite lifetime of the
intermediate one-photon states and the finite spectral width of the pulse imply that the
two routes are not strictly separable even perturbatively. 
The classification should therefore be understood in
the operational sense defined above.

\section{Mechanism of the exciton-to-dd conversion}
\label{app:mechanism}
\setcounter{equation}{0}
\renewcommand\theequation{C\arabic{equation}}
\setcounter{figure}{0}
\renewcommand\thefigure{C\arabic{figure}}
\begin{figure*}[t]
\includegraphics[angle=-0,width=0.33\textwidth]{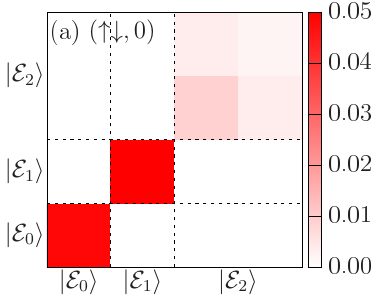}
\includegraphics[angle=-0,width=0.33\textwidth]{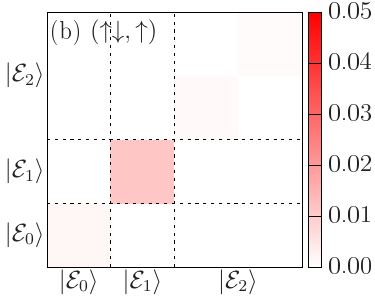}
\includegraphics[angle=-0,width=0.33\textwidth]{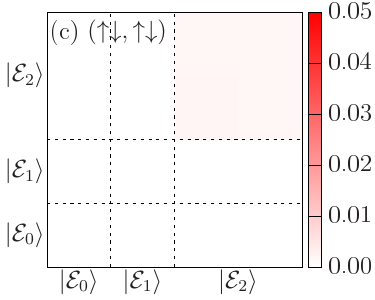}
\caption{(Color online) Matrix elements $|S_{mn}^{ji}|$
[Eq.~\eqref{eq:appC3}] of the local-configuration projections onto
(a) the exciton configuration $|\uparrow\downarrow,0\rangle$,
(b) the $O^{3}$ configuration $|\uparrow\downarrow,\uparrow\rangle$,
and (c) the $dd$ configuration
$|\uparrow\downarrow,\uparrow\downarrow\rangle$, evaluated among the
dominant eigenstates at the post-pulse time $t_{e}=16.0$. Dashed lines
separate the photon-number manifolds $m=0,1,2$; the finite
off-diagonal element within the $m=2$ manifold drives the
exciton-to-$dd$ conversion. Parameters: $L=8$, $U=10.0$,
$\delta=0.5$, $\Omega=11.0$, $A_{0}=0.054$.}
\label{fig:dimer-exciton}
\end{figure*}
To elucidate the origin of the post-pulse dynamics, we decompose the
photoexcited state into the eigenstates $|n\rangle$ of the static
Hamiltonian at the representative post-pulse time $t_e=16.0$,
following the procedure established in Ref.~\cite{cheng:prl2025}.
This analysis requires the \emph{full} spectrum of $H(0)$, whose dimension
grows exponentially with system size: in the half-filled $S_{z}=0$
sector, $\dim\mathcal{H}=\binom{L}{L/2}^{2}=4900$ for $L=8$, but
$853776$ for $L=12$. The Lanczos-based time evolution used in the
main text requires only the ground state and short Krylov sequences
and therefore remains feasible at $L=12$, whereas a full
diagonalization at that size is impractical. We therefore perform the
eigenstate decomposition for $L=8$, using the same pump parameters
$(\Omega,A_{0})=(11.0,0.054)$ as in the main text. We have verified
that the eight-site chain displays the same qualitative post-pulse
behavior as the $L=12$ chain in Fig.~5(b)---namely, a growing $dd$
population at an approximately constant double occupancy---so that the
$L=8$ analysis captures the mechanism underlying the exciton-to-$dd$
conversion.

The weights $p_{n}=|\langle n|\Psi(t_{e})\rangle|^{2}$ are
concentrated on a small number of eigenstates whose energies, measured
relative to the ground-state energy, lie close to integer multiples of
the photon energy, $E_{n}\approx E_{0}+m\Omega$. The four dominant
eigenstates together account for more than $97\%$ of the total weight.
Their energies are $E_{0}=0.000$, $E_{1}=\Omega-0.030$,
$E_{2}=2\Omega-0.131$, and $E_{3}=2\Omega-0.084$, with corresponding
weights $p_{0}=0.6190$, $p_{1}=0.3016$, $p_{2}=0.0401$, and
$p_{3}=0.0190$. We group these states into photon-number manifolds
labeled by $m$, with energies
\begin{equation}
\mathcal{E}_m^j=E_0+m\Omega+\delta \mathcal{E}_m^j,
\qquad |\delta \mathcal{E}_m^j|\ll\Omega,
\label{eq:appC1}
\end{equation}
where $j$ indexes the retained eigenstates within each manifold.
Specifically, the $m=0$ and $m=1$ manifolds each contain one dominant
eigenstate, whereas the $m=2$ manifold contains two. The post-pulse
wave function can therefore be approximated as
\begin{equation}
|\Psi(t_e+\Delta t)\rangle \approx
\sum_{m=0}^{2}\sum_{j=1}^{N_m}c_m^j(t_e)\,
e^{-i\mathcal{E}_m^j\Delta t}\,
|\mathcal{E}_m^j\rangle ,
\label{eq:appC2}
\end{equation}
where $c_m^j(t_e)=\langle \mathcal{E}_m^j|\Psi(t_e)\rangle$, and $N_m$ denotes
the number of retained eigenstates in manifold $m$, with
$N_0=N_1=1$ and $N_2=2$. For $A_0=0.054$, retaining manifolds up to
$m=2$ is sufficient to capture the essential post-pulse dynamics.

Inserting Eq.~\eqref{eq:appC2} into the expectation value of an
operator $\hat{O}$ separates it into inter-manifold and intra-manifold
contributions. The former oscillate rapidly at multiples of the pump
frequency, $e^{i(m-n)\Omega\Delta t}$, and merely modulate the dynamics
\cite{okamoto:njp2019}, the latter contain a static diagonal part and an
off-diagonal part,
\begin{align}
\langle \hat{O}\rangle_{m=n}^{i\neq j}
&= \sum_{m}\sum_{i\neq j} S_{mm}^{ji}\,
e^{i(\delta \mathcal{E}_m^j-\delta \mathcal{E}_m^i)\Delta t},\nonumber\\
S_{mn}^{ji} &= c_m^{j\ast}(t_e)\, c_n^{i}(t_e)\,
\langle \mathcal{E}_m^j|\hat{O}|\mathcal{E}_n^i\rangle ,
\label{eq:appC3}
\end{align}
which evolves on the slow scale set by the splittings
$\delta \mathcal{E}_m^j - \delta \mathcal{E}_m^i$ and therefore governs the genuine post-pulse
dynamics.

Figure~\ref{fig:dimer-exciton} shows $|S_{mn}^{ji}|$ onto the exciton
[Fig.~\ref{fig:dimer-exciton}(a)], $O^{3}$ [Fig.~\ref{fig:dimer-exciton}(b)], and $dd$
[Fig.~\ref{fig:dimer-exciton}(c)] configurations, restricted to the dominant
states.
Inter-manifold elements are negligible, whereas the off-diagonal element
connecting the two near-degenerate states within the $m = 2$
manifold---carrying predominantly excitonic and $dd$ character,
respectively---is finite. Their coherent superposition converts excitonic
weight into $dd$ weight while keeping the total double occupancy constant,
as observed in Fig.~\ref{fig:dimer_conf}(b). 
The exciton-to-$dd$ conversion is thus a
quantum-interference effect within the two-photon excited manifold. 
How these two-photon states are populated during the pulse was established in
Appendix~\ref{app:twophoton}. Further details of the eigenstate
decomposition and of the perturbative classification of the excitation
process can be found in Refs.~\cite{cheng:prl2025} and \cite{okamoto:sr2021}, respectively.

\acknowledgements
We acknowledge helpful discussions with Can Shao and Xuedong Tian. We gratefully acknowledge funding from the National Natural Science Foundation of China (Grant No. 12464018).
\bibliography{phmref}

%apsrev4-2.bst 2019-01-14 (MD) hand-edited version of apsrev4-1.bst
%Control: key (0)
%Control: author (8) initials jnrlst
%Control: editor formatted (1) identically to author
%Control: production of article title (0) allowed
%Control: page (0) single
%Control: year (1) truncated
%Control: production of eprint (0) enabled
\begin{thebibliography}{35}%
\makeatletter
\providecommand \@ifxundefined [1]{%
 \@ifx{#1\undefined}
}%
\providecommand \@ifnum [1]{%
 \ifnum #1\expandafter \@firstoftwo
 \else \expandafter \@secondoftwo
 \fi
}%
\providecommand \@ifx [1]{%
 \ifx #1\expandafter \@firstoftwo
 \else \expandafter \@secondoftwo
 \fi
}%
\providecommand \natexlab [1]{#1}%
\providecommand \enquote  [1]{``#1''}%
\providecommand \bibnamefont  [1]{#1}%
\providecommand \bibfnamefont [1]{#1}%
\providecommand \citenamefont [1]{#1}%
\providecommand \href@noop [0]{\@secondoftwo}%
\providecommand \href [0]{\begingroup \@sanitize@url \@href}%
\providecommand \@href[1]{\@@startlink{#1}\@@href}%
\providecommand \@@href[1]{\endgroup#1\@@endlink}%
\providecommand \@sanitize@url [0]{\catcode `\\12\catcode `\$12\catcode `\&12\catcode `\#12\catcode `\^12\catcode `\_12\catcode `\%12\relax}%
\providecommand \@@startlink[1]{}%
\providecommand \@@endlink[0]{}%
\providecommand \url  [0]{\begingroup\@sanitize@url \@url }%
\providecommand \@url [1]{\endgroup\@href {#1}{\urlprefix }}%
\providecommand \urlprefix  [0]{URL }%
\providecommand \Eprint [0]{\href }%
\providecommand \doibase [0]{https://doi.org/}%
\providecommand \selectlanguage [0]{\@gobble}%
\providecommand \bibinfo  [0]{\@secondoftwo}%
\providecommand \bibfield  [0]{\@secondoftwo}%
\providecommand \translation [1]{[#1]}%
\providecommand \BibitemOpen [0]{}%
\providecommand \bibitemStop [0]{}%
\providecommand \bibitemNoStop [0]{.\EOS\space}%
\providecommand \EOS [0]{\spacefactor3000\relax}%
\providecommand \BibitemShut  [1]{\csname bibitem#1\endcsname}%
\let\auto@bib@innerbib\@empty
%</preamble>
\bibitem [{\citenamefont {Aoki}\ \emph {et~al.}(2014)\citenamefont {Aoki}, \citenamefont {Tsuji}, \citenamefont {Eckstein}, \citenamefont {Kollar}, \citenamefont {Oka},\ and\ \citenamefont {Werner}}]{aoki:rmp2014}%
  \BibitemOpen
  \bibfield  {author} {\bibinfo {author} {\bibfnamefont {H.}~\bibnamefont {Aoki}}, \bibinfo {author} {\bibfnamefont {N.}~\bibnamefont {Tsuji}}, \bibinfo {author} {\bibfnamefont {M.}~\bibnamefont {Eckstein}}, \bibinfo {author} {\bibfnamefont {M.}~\bibnamefont {Kollar}}, \bibinfo {author} {\bibfnamefont {T.}~\bibnamefont {Oka}},\ and\ \bibinfo {author} {\bibfnamefont {P.}~\bibnamefont {Werner}},\ }\bibfield  {title} {\bibinfo {title} {{Nonequilibrium dynamical mean-field theory and its applications}},\ }\href {https://doi.org/10.1103/RevModPhys.86.779} {\bibfield  {journal} {\bibinfo  {journal} {Reviews of Modern Physics}\ }\textbf {\bibinfo {volume} {86}},\ \bibinfo {pages} {779} (\bibinfo {year} {2014})}\BibitemShut {NoStop}%
\bibitem [{\citenamefont {De~La~Torre}\ \emph {et~al.}(2021)\citenamefont {De~La~Torre}, \citenamefont {Kennes}, \citenamefont {Claassen}, \citenamefont {Gerber}, \citenamefont {McIver},\ and\ \citenamefont {Sentef}}]{delatorre:rmp2021}%
  \BibitemOpen
  \bibfield  {author} {\bibinfo {author} {\bibfnamefont {A.}~\bibnamefont {De~La~Torre}}, \bibinfo {author} {\bibfnamefont {D.~M.}\ \bibnamefont {Kennes}}, \bibinfo {author} {\bibfnamefont {M.}~\bibnamefont {Claassen}}, \bibinfo {author} {\bibfnamefont {S.}~\bibnamefont {Gerber}}, \bibinfo {author} {\bibfnamefont {J.~W.}\ \bibnamefont {McIver}},\ and\ \bibinfo {author} {\bibfnamefont {M.~A.}\ \bibnamefont {Sentef}},\ }\bibfield  {title} {\bibinfo {title} {{\emph{Colloquium:}} {{Nonthermal}} pathways to ultrafast control in quantum materials},\ }\href {https://doi.org/10.1103/RevModPhys.93.041002} {\bibfield  {journal} {\bibinfo  {journal} {Rev. Mod. Phys.}\ }\textbf {\bibinfo {volume} {93}},\ \bibinfo {pages} {041002} (\bibinfo {year} {2021})}\BibitemShut {NoStop}%
\bibitem [{\citenamefont {Hu}\ and\ \citenamefont {Meng}(2023)}]{husq:cpl2023}%
  \BibitemOpen
  \bibfield  {author} {\bibinfo {author} {\bibfnamefont {S.-Q.}\ \bibnamefont {Hu}}\ and\ \bibinfo {author} {\bibfnamefont {S.}~\bibnamefont {Meng}},\ }\bibfield  {title} {\bibinfo {title} {Ultrafast {{Condensed Matter Physics}} at {{Attoseconds}}},\ }\href {https://doi.org/10.1088/0256-307X/40/11/117801} {\bibfield  {journal} {\bibinfo  {journal} {Chinese Phys. Lett.}\ }\textbf {\bibinfo {volume} {40}},\ \bibinfo {pages} {117801} (\bibinfo {year} {2023})}\BibitemShut {NoStop}%
\bibitem [{\citenamefont {Murakami}\ \emph {et~al.}(2025)\citenamefont {Murakami}, \citenamefont {Gole{\v z}}, \citenamefont {Eckstein},\ and\ \citenamefont {Werner}}]{murakami:rmp2025}%
  \BibitemOpen
  \bibfield  {author} {\bibinfo {author} {\bibfnamefont {Y.}~\bibnamefont {Murakami}}, \bibinfo {author} {\bibfnamefont {D.}~\bibnamefont {Gole{\v z}}}, \bibinfo {author} {\bibfnamefont {M.}~\bibnamefont {Eckstein}},\ and\ \bibinfo {author} {\bibfnamefont {P.}~\bibnamefont {Werner}},\ }\bibfield  {title} {\bibinfo {title} {Photoinduced nonequilibrium states in {{Mott}} insulators},\ }\href {https://doi.org/10.1103/tkjh-lr83} {\bibfield  {journal} {\bibinfo  {journal} {Rev. Mod. Phys.}\ }\textbf {\bibinfo {volume} {97}},\ \bibinfo {pages} {035001} (\bibinfo {year} {2025})}\BibitemShut {NoStop}%
\bibitem [{\citenamefont {Mentink}\ \emph {et~al.}(2015)\citenamefont {Mentink}, \citenamefont {Balzer},\ and\ \citenamefont {Eckstein}}]{mentink:nc2015}%
  \BibitemOpen
  \bibfield  {author} {\bibinfo {author} {\bibfnamefont {J.~H.}\ \bibnamefont {Mentink}}, \bibinfo {author} {\bibfnamefont {K.}~\bibnamefont {Balzer}},\ and\ \bibinfo {author} {\bibfnamefont {M.}~\bibnamefont {Eckstein}},\ }\bibfield  {title} {\bibinfo {title} {Ultrafast and reversible control of the exchange interaction in {{Mott}} insulators},\ }\href {https://doi.org/10.1038/ncomms7708} {\bibfield  {journal} {\bibinfo  {journal} {Nat Commun}\ }\textbf {\bibinfo {volume} {6}},\ \bibinfo {pages} {6708} (\bibinfo {year} {2015})}\BibitemShut {NoStop}%
\bibitem [{\citenamefont {Kaneko}\ \emph {et~al.}(2019)\citenamefont {Kaneko}, \citenamefont {Shirakawa}, \citenamefont {Sorella},\ and\ \citenamefont {Yunoki}}]{kaneko:prl2019}%
  \BibitemOpen
  \bibfield  {author} {\bibinfo {author} {\bibfnamefont {T.}~\bibnamefont {Kaneko}}, \bibinfo {author} {\bibfnamefont {T.}~\bibnamefont {Shirakawa}}, \bibinfo {author} {\bibfnamefont {S.}~\bibnamefont {Sorella}},\ and\ \bibinfo {author} {\bibfnamefont {S.}~\bibnamefont {Yunoki}},\ }\bibfield  {title} {\bibinfo {title} {{Photoinduced $\eta$ Pairing in the Hubbard Model}},\ }\href {https://doi.org/10.1103/PhysRevLett.122.077002} {\bibfield  {journal} {\bibinfo  {journal} {Physical Review Letters}\ }\textbf {\bibinfo {volume} {122}},\ \bibinfo {pages} {077002} (\bibinfo {year} {2019})}\BibitemShut {NoStop}%
\bibitem [{\citenamefont {Murakami}\ \emph {et~al.}(2023)\citenamefont {Murakami}, \citenamefont {Takayoshi}, \citenamefont {Kaneko}, \citenamefont {L{\"a}uchli},\ and\ \citenamefont {Werner}}]{murakami:prl2023}%
  \BibitemOpen
  \bibfield  {author} {\bibinfo {author} {\bibfnamefont {Y.}~\bibnamefont {Murakami}}, \bibinfo {author} {\bibfnamefont {S.}~\bibnamefont {Takayoshi}}, \bibinfo {author} {\bibfnamefont {T.}~\bibnamefont {Kaneko}}, \bibinfo {author} {\bibfnamefont {A.~M.}\ \bibnamefont {L{\"a}uchli}},\ and\ \bibinfo {author} {\bibfnamefont {P.}~\bibnamefont {Werner}},\ }\bibfield  {title} {\bibinfo {title} {Spin, {{Charge}}, and {$\eta$} -{{Spin Separation}} in {{One-Dimensional Photodoped Mott Insulators}}},\ }\href {https://doi.org/10.1103/PhysRevLett.130.106501} {\bibfield  {journal} {\bibinfo  {journal} {Phys. Rev. Lett.}\ }\textbf {\bibinfo {volume} {130}},\ \bibinfo {pages} {106501} (\bibinfo {year} {2023})}\BibitemShut {NoStop}%
\bibitem [{\citenamefont {Rinc{\'o}n}\ and\ \citenamefont {Feiguin}(2021)}]{rincon:prb2021}%
  \BibitemOpen
  \bibfield  {author} {\bibinfo {author} {\bibfnamefont {J.}~\bibnamefont {Rinc{\'o}n}}\ and\ \bibinfo {author} {\bibfnamefont {A.~E.}\ \bibnamefont {Feiguin}},\ }\bibfield  {title} {\bibinfo {title} {Nonequilibrium optical response of a one-dimensional {{Mott}} insulator},\ }\href {https://doi.org/10.1103/PhysRevB.104.085122} {\bibfield  {journal} {\bibinfo  {journal} {Phys. Rev. B}\ }\textbf {\bibinfo {volume} {104}},\ \bibinfo {pages} {085122} (\bibinfo {year} {2021})}\BibitemShut {NoStop}%
\bibitem [{\citenamefont {Cheng}\ \emph {et~al.}(2025)\citenamefont {Cheng}, \citenamefont {Yang}, \citenamefont {Hu}, \citenamefont {Lu}, \citenamefont {Huang},\ and\ \citenamefont {Du}}]{cheng:prl2025}%
  \BibitemOpen
  \bibfield  {author} {\bibinfo {author} {\bibfnamefont {Z.}~\bibnamefont {Cheng}}, \bibinfo {author} {\bibfnamefont {L.}~\bibnamefont {Yang}}, \bibinfo {author} {\bibfnamefont {X.}~\bibnamefont {Hu}}, \bibinfo {author} {\bibfnamefont {H.}~\bibnamefont {Lu}}, \bibinfo {author} {\bibfnamefont {Z.}~\bibnamefont {Huang}},\ and\ \bibinfo {author} {\bibfnamefont {L.}~\bibnamefont {Du}},\ }\bibfield  {title} {\bibinfo {title} {New {{Pathway}} to {{Impact Ionization}} in a {{Photoexcited One-Dimensional Ionic Hubbard Model}}},\ }\href {https://doi.org/10.1103/jnzl-r8rm} {\bibfield  {journal} {\bibinfo  {journal} {Phys. Rev. Lett.}\ }\textbf {\bibinfo {volume} {135}},\ \bibinfo {pages} {136501} (\bibinfo {year} {2025})}\BibitemShut {NoStop}%
\bibitem [{\citenamefont {Nakamoto}\ \emph {et~al.}(2026)\citenamefont {Nakamoto}, \citenamefont {Murakami},\ and\ \citenamefont {Tsuji}}]{nakamoto:prb2026}%
  \BibitemOpen
  \bibfield  {author} {\bibinfo {author} {\bibfnamefont {T.}~\bibnamefont {Nakamoto}}, \bibinfo {author} {\bibfnamefont {Y.}~\bibnamefont {Murakami}},\ and\ \bibinfo {author} {\bibfnamefont {N.}~\bibnamefont {Tsuji}},\ }\bibfield  {title} {\bibinfo {title} {Photoemission signatures of photoinduced carriers and excitons in one-dimensional {{Mott}} insulators},\ }\href {https://doi.org/10.1103/bfhz-lhjk} {\bibfield  {journal} {\bibinfo  {journal} {Phys. Rev. B}\ }\textbf {\bibinfo {volume} {114}},\ \bibinfo {pages} {065119} (\bibinfo {year} {2026})}\BibitemShut {NoStop}%
\bibitem [{\citenamefont {Maeshima}\ and\ \citenamefont {Yonemitsu}(2006)}]{maeshima:prb2006}%
  \BibitemOpen
  \bibfield  {author} {\bibinfo {author} {\bibfnamefont {N.}~\bibnamefont {Maeshima}}\ and\ \bibinfo {author} {\bibfnamefont {K.}~\bibnamefont {Yonemitsu}},\ }\bibfield  {title} {\bibinfo {title} {Dynamics of photoexcited states in one-dimensional dimerized {{Mott}} insulators},\ }\href {https://doi.org/10.1103/PhysRevB.74.155105} {\bibfield  {journal} {\bibinfo  {journal} {Phys. Rev. B}\ }\textbf {\bibinfo {volume} {74}},\ \bibinfo {pages} {155105} (\bibinfo {year} {2006})}\BibitemShut {NoStop}%
\bibitem [{\citenamefont {Maeshima}\ and\ \citenamefont {Yonemitsu}(2007)}]{maeshima:jpsj2007}%
  \BibitemOpen
  \bibfield  {author} {\bibinfo {author} {\bibfnamefont {N.}~\bibnamefont {Maeshima}}\ and\ \bibinfo {author} {\bibfnamefont {K.}~\bibnamefont {Yonemitsu}},\ }\bibfield  {title} {\bibinfo {title} {Charge-{{Transfer Excitations}} in {{One-Dimensional Dimerized Mott Insulators}}},\ }\href {https://doi.org/10.1143/JPSJ.76.074713} {\bibfield  {journal} {\bibinfo  {journal} {J. Phys. Soc. Jpn.}\ }\textbf {\bibinfo {volume} {76}},\ \bibinfo {pages} {074713} (\bibinfo {year} {2007})}\BibitemShut {NoStop}%
\bibitem [{\citenamefont {Xu}\ \emph {et~al.}(2025)\citenamefont {Xu}, \citenamefont {Lu}, \citenamefont {Tohyama},\ and\ \citenamefont {Shao}}]{xur:prb2025}%
  \BibitemOpen
  \bibfield  {author} {\bibinfo {author} {\bibfnamefont {R.-H.}\ \bibnamefont {Xu}}, \bibinfo {author} {\bibfnamefont {H.}~\bibnamefont {Lu}}, \bibinfo {author} {\bibfnamefont {T.}~\bibnamefont {Tohyama}},\ and\ \bibinfo {author} {\bibfnamefont {C.}~\bibnamefont {Shao}},\ }\bibfield  {title} {\bibinfo {title} {Single-particle spectral function of the extended {{Peierls-Hubbard}} model at half-filling and quarter-filling},\ }\href {https://doi.org/10.1103/mgsz-pykh} {\bibfield  {journal} {\bibinfo  {journal} {Phys. Rev. B}\ }\textbf {\bibinfo {volume} {112}},\ \bibinfo {pages} {085131} (\bibinfo {year} {2025})}\BibitemShut {NoStop}%
\bibitem [{\citenamefont {Ye}\ \emph {et~al.}(2016)\citenamefont {Ye}, \citenamefont {Mu},\ and\ \citenamefont {Fan}}]{yebt:prb2016}%
  \BibitemOpen
  \bibfield  {author} {\bibinfo {author} {\bibfnamefont {B.-T.}\ \bibnamefont {Ye}}, \bibinfo {author} {\bibfnamefont {L.-Z.}\ \bibnamefont {Mu}},\ and\ \bibinfo {author} {\bibfnamefont {H.}~\bibnamefont {Fan}},\ }\bibfield  {title} {\bibinfo {title} {Entanglement spectrum of {{Su-Schrieffer-Heeger-Hubbard}} model},\ }\href {https://doi.org/10.1103/PhysRevB.94.165167} {\bibfield  {journal} {\bibinfo  {journal} {Phys. Rev. B}\ }\textbf {\bibinfo {volume} {94}},\ \bibinfo {pages} {165167} (\bibinfo {year} {2016})}\BibitemShut {NoStop}%
\bibitem [{\citenamefont {Fujita}\ and\ \citenamefont {Awaga}(1999)}]{fujita:sci1999}%
  \BibitemOpen
  \bibfield  {author} {\bibinfo {author} {\bibfnamefont {W.}~\bibnamefont {Fujita}}\ and\ \bibinfo {author} {\bibfnamefont {K.}~\bibnamefont {Awaga}},\ }\bibfield  {title} {\bibinfo {title} {Room-{{Temperature Magnetic Bistability}} in {{Organic Radical Crystals}}},\ }\href {https://doi.org/10.1126/science.286.5438.261} {\bibfield  {journal} {\bibinfo  {journal} {Science}\ }\textbf {\bibinfo {volume} {286}},\ \bibinfo {pages} {261} (\bibinfo {year} {1999})}\BibitemShut {NoStop}%
\bibitem [{\citenamefont {L{\'e}pine}\ \emph {et~al.}(1978)\citenamefont {L{\'e}pine}, \citenamefont {Caill{\'e}},\ and\ \citenamefont {Larochelle}}]{lepine:prb1978}%
  \BibitemOpen
  \bibfield  {author} {\bibinfo {author} {\bibfnamefont {Y.}~\bibnamefont {L{\'e}pine}}, \bibinfo {author} {\bibfnamefont {A.}~\bibnamefont {Caill{\'e}}},\ and\ \bibinfo {author} {\bibfnamefont {V.}~\bibnamefont {Larochelle}},\ }\bibfield  {title} {\bibinfo {title} {Potassium-tetracyanoquinodimethane ({{K-TCNQ}}): {{A}} spin-{{Peierls}} system},\ }\href {https://doi.org/10.1103/PhysRevB.18.3585} {\bibfield  {journal} {\bibinfo  {journal} {Phys. Rev. B}\ }\textbf {\bibinfo {volume} {18}},\ \bibinfo {pages} {3585} (\bibinfo {year} {1978})}\BibitemShut {NoStop}%
\bibitem [{\citenamefont {Koshihara}\ \emph {et~al.}(1991)\citenamefont {Koshihara}, \citenamefont {Tokura}, \citenamefont {Iwasa},\ and\ \citenamefont {Koda}}]{koshihara:prb1991}%
  \BibitemOpen
  \bibfield  {author} {\bibinfo {author} {\bibfnamefont {S.}~\bibnamefont {Koshihara}}, \bibinfo {author} {\bibfnamefont {Y.}~\bibnamefont {Tokura}}, \bibinfo {author} {\bibfnamefont {Y.}~\bibnamefont {Iwasa}},\ and\ \bibinfo {author} {\bibfnamefont {T.}~\bibnamefont {Koda}},\ }\bibfield  {title} {\bibinfo {title} {Inverse {{Peierls}} transition induced by photoexcitation in potassium tetracyanoquinodimethane crystals},\ }\href {https://doi.org/10.1103/PhysRevB.44.431} {\bibfield  {journal} {\bibinfo  {journal} {Phys. Rev. B}\ }\textbf {\bibinfo {volume} {44}},\ \bibinfo {pages} {431} (\bibinfo {year} {1991})}\BibitemShut {NoStop}%
\bibitem [{\citenamefont {Matsuzaki}\ \emph {et~al.}(2003)\citenamefont {Matsuzaki}, \citenamefont {Fujita}, \citenamefont {Awaga},\ and\ \citenamefont {Okamoto}}]{matsuzaki:prl2003}%
  \BibitemOpen
  \bibfield  {author} {\bibinfo {author} {\bibfnamefont {H.}~\bibnamefont {Matsuzaki}}, \bibinfo {author} {\bibfnamefont {W.}~\bibnamefont {Fujita}}, \bibinfo {author} {\bibfnamefont {K.}~\bibnamefont {Awaga}},\ and\ \bibinfo {author} {\bibfnamefont {H.}~\bibnamefont {Okamoto}},\ }\bibfield  {title} {\bibinfo {title} {Photoinduced {{Phase Transition}} in an {{Organic Radical Crystal}} with {{Room-Temperature Optical}} and {{Magnetic Bistability}}},\ }\href {https://doi.org/10.1103/PhysRevLett.91.017403} {\bibfield  {journal} {\bibinfo  {journal} {Phys. Rev. Lett.}\ }\textbf {\bibinfo {volume} {91}},\ \bibinfo {pages} {017403} (\bibinfo {year} {2003})}\BibitemShut {NoStop}%
\bibitem [{\citenamefont {Okamoto}\ \emph {et~al.}(2006)\citenamefont {Okamoto}, \citenamefont {Ikegami}, \citenamefont {Wakabayashi}, \citenamefont {Ishige}, \citenamefont {Togo}, \citenamefont {Kishida},\ and\ \citenamefont {Matsuzaki}}]{okamoto:prl2006}%
  \BibitemOpen
  \bibfield  {author} {\bibinfo {author} {\bibfnamefont {H.}~\bibnamefont {Okamoto}}, \bibinfo {author} {\bibfnamefont {K.}~\bibnamefont {Ikegami}}, \bibinfo {author} {\bibfnamefont {T.}~\bibnamefont {Wakabayashi}}, \bibinfo {author} {\bibfnamefont {Y.}~\bibnamefont {Ishige}}, \bibinfo {author} {\bibfnamefont {J.}~\bibnamefont {Togo}}, \bibinfo {author} {\bibfnamefont {H.}~\bibnamefont {Kishida}},\ and\ \bibinfo {author} {\bibfnamefont {H.}~\bibnamefont {Matsuzaki}},\ }\bibfield  {title} {\bibinfo {title} {Ultrafast {{Photoinduced Melting}} of a {{Spin-Peierls Phase}} in an {{Organic Charge-Transfer Compound}}, {{K-Tetracyanoquinodimethane}}},\ }\href {https://doi.org/10.1103/PhysRevLett.96.037405} {\bibfield  {journal} {\bibinfo  {journal} {Phys. Rev. Lett.}\ }\textbf {\bibinfo {volume} {96}},\ \bibinfo {pages} {037405} (\bibinfo {year} {2006})}\BibitemShut {NoStop}%
\bibitem [{\citenamefont {{Al-Hassanieh}}\ \emph {et~al.}(2008)\citenamefont {{Al-Hassanieh}}, \citenamefont {Reboredo}, \citenamefont {Feiguin}, \citenamefont {Gonz{\'a}lez},\ and\ \citenamefont {Dagotto}}]{Al-Hassanieh:prl2008}%
  \BibitemOpen
  \bibfield  {author} {\bibinfo {author} {\bibfnamefont {K.~A.}\ \bibnamefont {{Al-Hassanieh}}}, \bibinfo {author} {\bibfnamefont {F.~A.}\ \bibnamefont {Reboredo}}, \bibinfo {author} {\bibfnamefont {A.~E.}\ \bibnamefont {Feiguin}}, \bibinfo {author} {\bibfnamefont {I.}~\bibnamefont {Gonz{\'a}lez}},\ and\ \bibinfo {author} {\bibfnamefont {E.}~\bibnamefont {Dagotto}},\ }\bibfield  {title} {\bibinfo {title} {Excitons in the {{One-Dimensional Hubbard Model}}: {{A Real-Time Study}}},\ }\href {https://doi.org/10.1103/PhysRevLett.100.166403} {\bibfield  {journal} {\bibinfo  {journal} {Phys. Rev. Lett.}\ }\textbf {\bibinfo {volume} {100}},\ \bibinfo {pages} {166403} (\bibinfo {year} {2008})}\BibitemShut {NoStop}%
\bibitem [{\citenamefont {Murakami}\ \emph {et~al.}(2021)\citenamefont {Murakami}, \citenamefont {Takayoshi}, \citenamefont {Koga},\ and\ \citenamefont {Werner}}]{murakami:prb2021}%
  \BibitemOpen
  \bibfield  {author} {\bibinfo {author} {\bibfnamefont {Y.}~\bibnamefont {Murakami}}, \bibinfo {author} {\bibfnamefont {S.}~\bibnamefont {Takayoshi}}, \bibinfo {author} {\bibfnamefont {A.}~\bibnamefont {Koga}},\ and\ \bibinfo {author} {\bibfnamefont {P.}~\bibnamefont {Werner}},\ }\bibfield  {title} {\bibinfo {title} {High-harmonic generation in one-dimensional {{Mott}} insulators},\ }\href {https://doi.org/10.1103/PhysRevB.103.035110} {\bibfield  {journal} {\bibinfo  {journal} {Phys. Rev. B}\ }\textbf {\bibinfo {volume} {103}},\ \bibinfo {pages} {035110} (\bibinfo {year} {2021})}\BibitemShut {NoStop}%
\bibitem [{\citenamefont {Yamaguchi}\ \emph {et~al.}(2022)\citenamefont {Yamaguchi}, \citenamefont {Iwano},\ and\ \citenamefont {Okamoto}}]{yamaguchi:prb2022}%
  \BibitemOpen
  \bibfield  {author} {\bibinfo {author} {\bibfnamefont {T.}~\bibnamefont {Yamaguchi}}, \bibinfo {author} {\bibfnamefont {K.}~\bibnamefont {Iwano}},\ and\ \bibinfo {author} {\bibfnamefont {H.}~\bibnamefont {Okamoto}},\ }\bibfield  {title} {\bibinfo {title} {Photoinduced {{Drude}} weights critically enhanced by charge fluctuations in a one-dimensional {{Mott}} insulator},\ }\href {https://doi.org/10.1103/PhysRevB.106.L081119} {\bibfield  {journal} {\bibinfo  {journal} {Phys. Rev. B}\ }\textbf {\bibinfo {volume} {106}},\ \bibinfo {pages} {L081119} (\bibinfo {year} {2022})}\BibitemShut {NoStop}%
\bibitem [{\citenamefont {Shao}\ \emph {et~al.}(2024)\citenamefont {Shao}, \citenamefont {Tohyama},\ and\ \citenamefont {Lu}}]{shaocan:prb2024}%
  \BibitemOpen
  \bibfield  {author} {\bibinfo {author} {\bibfnamefont {C.}~\bibnamefont {Shao}}, \bibinfo {author} {\bibfnamefont {T.}~\bibnamefont {Tohyama}},\ and\ \bibinfo {author} {\bibfnamefont {H.}~\bibnamefont {Lu}},\ }\bibfield  {title} {\bibinfo {title} {Photoinduced phase switching from mott insulator to metallic state in the quarter-filled peierls-hubbard model},\ }\href {https://doi.org/10.1103/PhysRevB.110.245121} {\bibfield  {journal} {\bibinfo  {journal} {Phys. Rev. B}\ }\textbf {\bibinfo {volume} {110}},\ \bibinfo {pages} {245121} (\bibinfo {year} {2024})}\BibitemShut {NoStop}%
\bibitem [{\citenamefont {Li}\ \emph {et~al.}(2026)\citenamefont {Li}, \citenamefont {Liu}, \citenamefont {Zhao}, \citenamefont {Lu},\ and\ \citenamefont {Shao}}]{shaocan:cpb2026}%
  \BibitemOpen
  \bibfield  {author} {\bibinfo {author} {\bibfnamefont {Y.-P.}\ \bibnamefont {Li}}, \bibinfo {author} {\bibfnamefont {Y.-C.}\ \bibnamefont {Liu}}, \bibinfo {author} {\bibfnamefont {Y.-Z.}\ \bibnamefont {Zhao}}, \bibinfo {author} {\bibfnamefont {H.}~\bibnamefont {Lu}},\ and\ \bibinfo {author} {\bibfnamefont {C.}~\bibnamefont {Shao}},\ }\bibfield  {title} {\bibinfo {title} {Photoexcitation of the one-dimensional extended {{Peierls}}--{{Hubbard}} model at quarter-filling},\ }\href {https://doi.org/10.1088/1674-1056/ae27af} {\bibfield  {journal} {\bibinfo  {journal} {Chinese Phys. B}\ }\textbf {\bibinfo {volume} {35}},\ \bibinfo {pages} {057104} (\bibinfo {year} {2026})}\BibitemShut {NoStop}%
\bibitem [{\citenamefont {Werner}\ and\ \citenamefont {Eckstein}(2016)}]{werner:sd2016}%
  \BibitemOpen
  \bibfield  {author} {\bibinfo {author} {\bibfnamefont {P.}~\bibnamefont {Werner}}\ and\ \bibinfo {author} {\bibfnamefont {M.}~\bibnamefont {Eckstein}},\ }\bibfield  {title} {\bibinfo {title} {Effective doublon and hole temperatures in the photo-doped dynamic {{Hubbard}} model},\ }\href {https://doi.org/10.1063/1.4935245} {\bibfield  {journal} {\bibinfo  {journal} {Struct. Dyn.}\ }\textbf {\bibinfo {volume} {3}},\ \bibinfo {pages} {023603} (\bibinfo {year} {2016})}\BibitemShut {NoStop}%
\bibitem [{\citenamefont {Kauch}\ \emph {et~al.}(2020)\citenamefont {Kauch}, \citenamefont {Worm}, \citenamefont {Prauhart}, \citenamefont {Innerberger}, \citenamefont {Watzenb{\"o}ck},\ and\ \citenamefont {Held}}]{kauch:prb2020}%
  \BibitemOpen
  \bibfield  {author} {\bibinfo {author} {\bibfnamefont {A.}~\bibnamefont {Kauch}}, \bibinfo {author} {\bibfnamefont {P.}~\bibnamefont {Worm}}, \bibinfo {author} {\bibfnamefont {P.}~\bibnamefont {Prauhart}}, \bibinfo {author} {\bibfnamefont {M.}~\bibnamefont {Innerberger}}, \bibinfo {author} {\bibfnamefont {C.}~\bibnamefont {Watzenb{\"o}ck}},\ and\ \bibinfo {author} {\bibfnamefont {K.}~\bibnamefont {Held}},\ }\bibfield  {title} {\bibinfo {title} {Enhancement of impact ionization in {{Hubbard}} clusters by disorder and next-nearest-neighbor hopping},\ }\href {https://doi.org/10.1103/PhysRevB.102.245125} {\bibfield  {journal} {\bibinfo  {journal} {Phys. Rev. B}\ }\textbf {\bibinfo {volume} {102}},\ \bibinfo {pages} {245125} (\bibinfo {year} {2020})}\BibitemShut {NoStop}%
\bibitem [{\citenamefont {Innerberger}\ \emph {et~al.}(2020)\citenamefont {Innerberger}, \citenamefont {Worm}, \citenamefont {Prauhart},\ and\ \citenamefont {Kauch}}]{innerberger:epjp2020}%
  \BibitemOpen
  \bibfield  {author} {\bibinfo {author} {\bibfnamefont {M.}~\bibnamefont {Innerberger}}, \bibinfo {author} {\bibfnamefont {P.}~\bibnamefont {Worm}}, \bibinfo {author} {\bibfnamefont {P.}~\bibnamefont {Prauhart}},\ and\ \bibinfo {author} {\bibfnamefont {A.}~\bibnamefont {Kauch}},\ }\bibfield  {title} {\bibinfo {title} {Electron-light interaction in nonequilibrium: Exact diagonalization for time-dependent {{Hubbard Hamiltonians}}},\ }\href {https://doi.org/10.1140/epjp/s13360-020-00919-2} {\bibfield  {journal} {\bibinfo  {journal} {Eur. Phys. J. Plus}\ }\textbf {\bibinfo {volume} {135}},\ \bibinfo {pages} {922} (\bibinfo {year} {2020})}\BibitemShut {NoStop}%
\bibitem [{\citenamefont {Blum}\ \emph {et~al.}(2025)\citenamefont {Blum}, \citenamefont {Noack},\ and\ \citenamefont {Manmana}}]{blum:prb2025}%
  \BibitemOpen
  \bibfield  {author} {\bibinfo {author} {\bibfnamefont {T.}~\bibnamefont {Blum}}, \bibinfo {author} {\bibfnamefont {R.~M.}\ \bibnamefont {Noack}},\ and\ \bibinfo {author} {\bibfnamefont {S.~R.}\ \bibnamefont {Manmana}},\ }\bibfield  {title} {\bibinfo {title} {Time evolution of the local density of states of strongly correlated fermions coupled to a nanoprobe},\ }\href {https://doi.org/10.1103/PhysRevB.111.035152} {\bibfield  {journal} {\bibinfo  {journal} {Phys. Rev. B}\ }\textbf {\bibinfo {volume} {111}},\ \bibinfo {pages} {035152} (\bibinfo {year} {2025})}\BibitemShut {NoStop}%
\bibitem [{\citenamefont {Xie}\ \emph {et~al.}(2023)\citenamefont {Xie}, \citenamefont {Zhao}, \citenamefont {Lu}, \citenamefont {Huang}, \citenamefont {Fiete}, \citenamefont {Hu},\ and\ \citenamefont {Du}}]{xiez:prb2023}%
  \BibitemOpen
  \bibfield  {author} {\bibinfo {author} {\bibfnamefont {Z.}~\bibnamefont {Xie}}, \bibinfo {author} {\bibfnamefont {M.}~\bibnamefont {Zhao}}, \bibinfo {author} {\bibfnamefont {H.}~\bibnamefont {Lu}}, \bibinfo {author} {\bibfnamefont {Z.}~\bibnamefont {Huang}}, \bibinfo {author} {\bibfnamefont {G.~A.}\ \bibnamefont {Fiete}}, \bibinfo {author} {\bibfnamefont {X.}~\bibnamefont {Hu}},\ and\ \bibinfo {author} {\bibfnamefont {L.}~\bibnamefont {Du}},\ }\bibfield  {title} {\bibinfo {title} {Quench dynamics in the one-dimensional mass-imbalanced ionic {{Hubbard}} model},\ }\href {https://doi.org/10.1103/PhysRevB.107.195147} {\bibfield  {journal} {\bibinfo  {journal} {Phys. Rev. B}\ }\textbf {\bibinfo {volume} {107}},\ \bibinfo {pages} {195147} (\bibinfo {year} {2023})}\BibitemShut {NoStop}%
\bibitem [{\citenamefont {Lenar{\v c}i{\v c}}\ \emph {et~al.}(2014)\citenamefont {Lenar{\v c}i{\v c}}, \citenamefont {Gole{\v z}}, \citenamefont {Bon{\v c}a},\ and\ \citenamefont {Prelov{\v s}ek}}]{lenarcic:prb2014}%
  \BibitemOpen
  \bibfield  {author} {\bibinfo {author} {\bibfnamefont {Z.}~\bibnamefont {Lenar{\v c}i{\v c}}}, \bibinfo {author} {\bibfnamefont {D.}~\bibnamefont {Gole{\v z}}}, \bibinfo {author} {\bibfnamefont {J.}~\bibnamefont {Bon{\v c}a}},\ and\ \bibinfo {author} {\bibfnamefont {P.}~\bibnamefont {Prelov{\v s}ek}},\ }\bibfield  {title} {\bibinfo {title} {Optical response of highly excited particles in a strongly correlated system},\ }\href {https://doi.org/10.1103/PhysRevB.89.125123} {\bibfield  {journal} {\bibinfo  {journal} {Phys. Rev. B}\ }\textbf {\bibinfo {volume} {89}},\ \bibinfo {pages} {125123} (\bibinfo {year} {2014})}\BibitemShut {NoStop}%
\bibitem [{\citenamefont {Ueda}\ \emph {et~al.}(2026)\citenamefont {Ueda}, \citenamefont {Sarkar}, \citenamefont {Lenar{\v c}i{\v c}}, \citenamefont {Gole{\v z}}, \citenamefont {Kuroki},\ and\ \citenamefont {Kaneko}}]{ueda:prb2026}%
  \BibitemOpen
  \bibfield  {author} {\bibinfo {author} {\bibfnamefont {R.}~\bibnamefont {Ueda}}, \bibinfo {author} {\bibfnamefont {M.}~\bibnamefont {Sarkar}}, \bibinfo {author} {\bibfnamefont {Z.}~\bibnamefont {Lenar{\v c}i{\v c}}}, \bibinfo {author} {\bibfnamefont {D.}~\bibnamefont {Gole{\v z}}}, \bibinfo {author} {\bibfnamefont {K.}~\bibnamefont {Kuroki}},\ and\ \bibinfo {author} {\bibfnamefont {T.}~\bibnamefont {Kaneko}},\ }\bibfield  {title} {\bibinfo {title} {Doublon-holon pairing state in photodoped {{Mott}} insulators},\ }\href {https://doi.org/10.1103/dc6n-hrzj} {\bibfield  {journal} {\bibinfo  {journal} {Phys. Rev. B}\ }\textbf {\bibinfo {volume} {113}},\ \bibinfo {pages} {L161109} (\bibinfo {year} {2026})}\BibitemShut {NoStop}%
\bibitem [{\citenamefont {Kennes}\ \emph {et~al.}(2020)\citenamefont {Kennes}, \citenamefont {Karrasch},\ and\ \citenamefont {Millis}}]{kennes:prb2020}%
  \BibitemOpen
  \bibfield  {author} {\bibinfo {author} {\bibfnamefont {D.~M.}\ \bibnamefont {Kennes}}, \bibinfo {author} {\bibfnamefont {C.}~\bibnamefont {Karrasch}},\ and\ \bibinfo {author} {\bibfnamefont {A.~J.}\ \bibnamefont {Millis}},\ }\bibfield  {title} {\bibinfo {title} {Loschmidt-amplitude wave function spectroscopy and the physics of dynamically driven phase transitions},\ }\href {https://doi.org/10.1103/PhysRevB.101.081106} {\bibfield  {journal} {\bibinfo  {journal} {Phys. Rev. B}\ }\textbf {\bibinfo {volume} {101}},\ \bibinfo {pages} {081106} (\bibinfo {year} {2020})}\BibitemShut {NoStop}%
\bibitem [{\citenamefont {Maislinger}\ and\ \citenamefont {Evertz}(2022)}]{maislinger:prb2022}%
  \BibitemOpen
  \bibfield  {author} {\bibinfo {author} {\bibfnamefont {F.}~\bibnamefont {Maislinger}}\ and\ \bibinfo {author} {\bibfnamefont {H.~G.}\ \bibnamefont {Evertz}},\ }\bibfield  {title} {\bibinfo {title} {Impact ionization and multiple photon absorption in the two-dimensional photoexcited {{Hubbard}} model},\ }\href {https://doi.org/10.1103/PhysRevB.105.045114} {\bibfield  {journal} {\bibinfo  {journal} {Phys. Rev. B}\ }\textbf {\bibinfo {volume} {105}},\ \bibinfo {pages} {045114} (\bibinfo {year} {2022})}\BibitemShut {NoStop}%
\bibitem [{\citenamefont {Okamoto}\ and\ \citenamefont {Peronaci}(2021)}]{okamoto:sr2021}%
  \BibitemOpen
  \bibfield  {author} {\bibinfo {author} {\bibfnamefont {J.}~\bibnamefont {Okamoto}}\ and\ \bibinfo {author} {\bibfnamefont {F.}~\bibnamefont {Peronaci}},\ }\bibfield  {title} {\bibinfo {title} {Floquet prethermalization and {{Rabi}} oscillations in optically excited {{Hubbard}} clusters},\ }\href {https://doi.org/10.1038/s41598-021-97104-x} {\bibfield  {journal} {\bibinfo  {journal} {Sci Rep}\ }\textbf {\bibinfo {volume} {11}},\ \bibinfo {pages} {17994} (\bibinfo {year} {2021})}\BibitemShut {NoStop}%
\bibitem [{\citenamefont {Okamoto}(2019)}]{okamoto:njp2019}%
  \BibitemOpen
  \bibfield  {author} {\bibinfo {author} {\bibfnamefont {J.}~\bibnamefont {Okamoto}},\ }\bibfield  {title} {\bibinfo {title} {{Time-dependent spectral properties of a photoexcited one-dimensional ionic Hubbard model: an exact diagonalization study}},\ }\href {https://doi.org/10.1088/1367-2630/ab5c54} {\bibfield  {journal} {\bibinfo  {journal} {New Journal of Physics}\ }\textbf {\bibinfo {volume} {21}},\ \bibinfo {pages} {123040} (\bibinfo {year} {2019})}\BibitemShut {NoStop}%
\end{thebibliography}%
\end{document}